\documentclass[journal]{IEEEtran}

\usepackage{xcolor,soul,framed} 
\colorlet{shadecolor}{yellow}
\usepackage[pdftex]{graphicx}
\graphicspath{{../pdf/}{../jpeg/}}
\DeclareGraphicsExtensions{.pdf,.jpeg,.png}
\usepackage{amsmath}
\usepackage{amssymb}
\usepackage{mathtools,amsthm}
\usepackage{comment}
\usepackage{graphicx}
\usepackage{caption}
\usepackage{booktabs,tabularx, array, siunitx}
\usepackage{subcaption}
\usepackage{hyperref}
\usepackage{xcolor}

\theoremstyle{definition}

\newtheorem{proposition}{Proposition}
\usepackage[ruled,linesnumbered]{algorithm2e}
\SetKw{Break}{break}
\let\labelindent\relax
\usepackage{enumitem}
\begin{document}
    \title{Trading Delay for Discounts: Joint Contract and Energy Management for AI Data Centers}
  \author{Zijun~Zhan,
        Yaxian~Dong,
        Daniel~Mawunyo~Doe,
        Yuqing~Hu,
        Shaohua Cao,
        and~Zhu~Han,
        \thanks{Zijun Zhan is with the Department of Electrical and Computer Engineering, University of Houston, 4800 Calhoun Rd, Houston, TX 77004, USA. E-mail: zzhan@uh.edu} 
         \thanks{Yaxian Dong and Yuqing Hu are with the Department of Architectural Engineering, The Pennsylvania State University, University Park, PA 16802, USA (E-mail: yzd5221@psu.edu and yfh5204@psu.edu)}
	\thanks{Daniel Mawunyo Doe is with the Department of Electrical and Computer Engineering, Prairie View A\&M University, 100 University Dr, Prairie View, TX 77446, USA. Email: dmdoe@pvamu.edu}
         \thanks{Shaohua Cao is with the Qingdao Institute of Software, College of Computer Science and Technology, China University of Petroleum (East China), Qingdao 266580, China. E-mail:shaohuacao@upc.edu.cn}
         \thanks{Zhu Han is with the Department of Electrical and Computer Engineering, University of Houston, 4800 Calhoun Rd, Houston, TX 77004, USA. E-mail: hanzhu22@gmail.com}
}

\maketitle

\begin{abstract}
Service discounts can incentivize large language model (LLM) users to give AI data centers more flexibility in how they execute workloads. This flexibility lets data centers lower energy costs, reduce peak power demand, and ease grid stress while meeting workload requirements. However, the current flat discount plan offers a 50\% service discount for 24 hours of execution flexibility without accounting for users’ heterogeneous and private effective delay sensitivities. In this paper, we jointly design multiple maximum-deferral–discount contracts for different users' effective delay sensitivities and optimize energy-aware LLM workload scheduling, so as to maximize AI data center profit and satisfy users' private needs. To improve computational tractability, we analytically eliminate the discount variables and derive an equivalent cumulative scheduling formulation for LLM tasks. We then reformulate the joint optimization problem as a compact mixed-integer linear program and apply Benders decomposition to coordinate contract design and workload scheduling. We evaluate the proposed method through simulation experiments using BurstGPT workloads and power profiles based on data from the California Independent System Operator. Across workload scenarios, the proposed method increases hourly profit by 4.49\%–28.63\% relative to the flat discount benchmark and solves the largest tested instance in 0.245 s. The economic benefits depend on the magnitude of workload bursts relative to AI data centers' processing capacity and the compensation for task deferral. The code is available at \url{https://github.com/Zijun0819/contract_ai_data_center}.
\end{abstract}


\IEEEpeerreviewmaketitle

\section{Introduction}
\IEEEPARstart{T}{he} widespread application of large language models (LLMs) has increased the demand for LLM inference services in AI data centers. AI data centers may need to process millions of LLM inference tasks each day, requiring substantial computing resources and electricity \cite{jaiswal2025sageserve, nixon2026year}. The energy cost is a significant component of the operating cost of the AI data center \cite{stojkovic2025dynamollm, lee2026beam}. Notably, LLM tasks have heterogeneous execution requirements. Interactive LLM inference tasks require prompt responses, whereas offline LLM inference tasks, such as document processing and large-scale data analysis, can tolerate longer completion windows \cite{zhao2026blendserve}. This heterogeneity lets us schedule LLM workloads based on available computing capacity and electricity supply, improving the economic performance of AI data centers.

Asynchronous LLM inference task execution lets us schedule LLM workloads.  For instance, all of the leading LLM providers offer a 50\% discount pricing strategy for LLM inference tasks completed within 24 hours \cite{openai2026batch, anthropic2026batch}.  Notably, we can schedule flexible LLM tasks to slots with lower day-ahead electricity prices while reducing grid imports. By doing so, we can not only reduce grid import expenditure but also relieve the AI data center's capacity shortages. However, a flat 24-hour deferral plan neglects the fact that different LLM tasks possess distinct delay sensitivities. Some flexible LLM inference tasks might have to choose to execute immediately because the 24-hour deferral plan might impair their utility. Meanwhile, delay sensitivities of LLM tasks are hidden information to the AI data center. For instance, user A might need a document processing result for a meeting starting in 15 minutes. Instead, user B might tolerate the document processing result in 1 hour while cooking. The AI data center cannot directly observe the delay sensitivities of LLM users from the LLM task alone. 


\begin{figure*}[!t]
    \centering
    \includegraphics[width=1\linewidth]{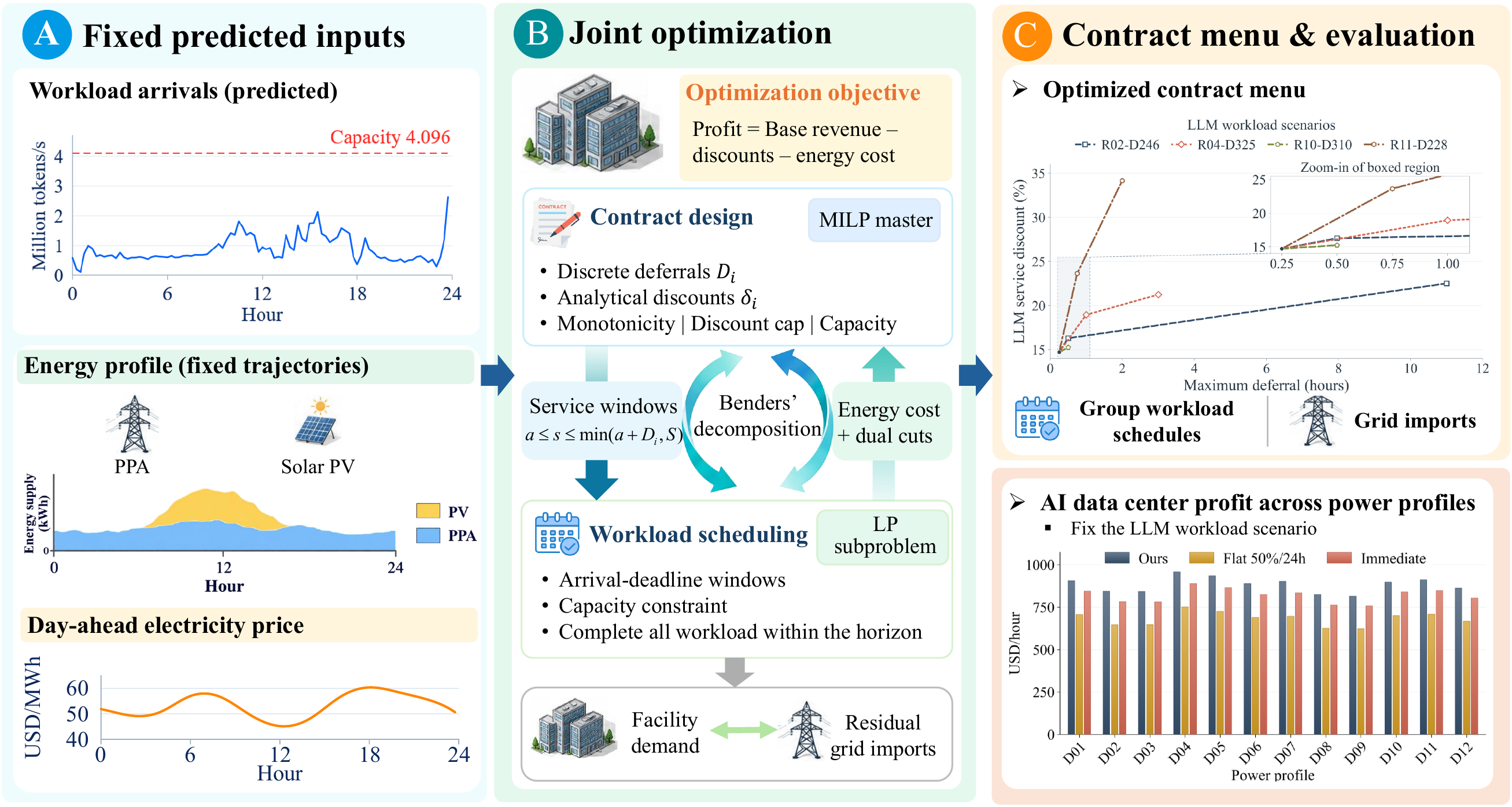}
    \caption{Framework of the joint contract menu design and LLM workload scheduling. Part A describes the inputs to our proposed method. Part B illustrates the workflow for deriving the contract menu. Part C presents an example of the optimized flexible contract menus and the evaluation results.}
    \label{fig:framework}
    \vspace{-7mm}
\end{figure*}

Consequently, we intend to investigate the following research question: \emph{How should an AI data center jointly design deferral--discount menus and schedule LLM workloads to maximize its profit while satisfying users' private needs?} This research question belongs to the realm of incentive mechanism design, and it is challenging due to three factors. First, different LLM users have varying delay sensitivities and values in LLM tasks, but the AI data center cannot observe this information. Second, the optimization horizon may include millions or billions of LLM tasks, making LLM workload scheduling intractable. Third, menu design is coupled with LLM workload scheduling, where the scheduling deadline of LLM tasks depends on the derived menu.

Existing studies have investigated LLM inference scheduling, incentive mechanisms for data center flexibility, and pricing and contract design for AI services. Specifically, the authors in \cite{jaiswal2025sageserve, lee2026beam} exploit heterogeneous latency requirements of LLM inference tasks and deferred batches to improve computing resource utilization and energy efficiency. Data center mechanisms compensate for workload shifting through electricity market payments and benefit redistribution \cite{zhang2022remunerating, wu2023incentivizing}. The authors in \cite{zhan2018extending, jiang2023pricing, qu2026flexibility} model the pricing strategy between the data center operator and users using deadline-dependent rewards, time-varying service prices, and incentive payments. The authors in \cite{ye2025optimizing, wu2026qoe, ji2025edge} proposed using contract theory, quality-of-experience (QoE)-based rewards, and auction theory to coordinate AI service generation quality, latency requirements, and computing resource allocation. The authors in \cite{wang2026multitenant} further couple incentive mechanism design with LLM inference model adaptation and battery energy scheduling. The authors in \cite{mcdougall2026pricing} design LLM service menus under private delay preferences of LLM users, while accounting for queueing dynamics and capacity constraints. Diverging from previous studies, we jointly design discrete contract menus under private effective delay sensitivities of LLM tasks and schedule LLM tasks across different time slots.

Because of information asymmetry between the AI data center and LLM users, we can use contract theory to design an incentive mechanism \cite{li2023book}. As shown in Fig. \ref{fig:framework}, we propose a contract-theory-based framework for joint contract menu design and energy-aware LLM workload scheduling. Specifically, as illustrated in Part A, we leverage predicted LLM workload arrivals, the campus energy profile, and day-ahead electricity prices to model the AI data center's utility function. In Part B, we formulate a joint optimization problem that includes contract design and LLM workload scheduling. The joint optimization problem is subject to individual rationality (IR), incentive compatibility (IC), monotonicity, and deadline and capacity constraints for LLM workload scheduling. To ensure computational tractability, we reduce the dimension of the optimization variables by analytically eliminating the discount variable and aggregating LLM workload scheduling. We then formulate the joint optimization problem as a compact mixed-integer linear program and develop a Benders decomposition algorithm to solve it. Lastly, as presented in Part C, we evaluate the contract structure, economic performance, and computational tractability using BurstGPT workload scenarios \cite{wang2025burstgpt} and California Independent System Operator (CAISO)-based power profiles \cite{caiso_oasis, caiso_oasis_api, caiso_supply}.

We summarize the main contributions of this paper as follows:
\begin{itemize}
    \item[1)] \textbf{Joint incentive mechanism design and scheduling formulation:} We formulate an AI data center profit maximization problem that jointly optimizes maximum deferrals, service discounts, and LLM workload allocation. The contract menu design accounts for private effective delay sensitivities, including delay tolerance and valuation, of LLM tasks through IR and IC constraints. The scheduling problem is coupled with the contract menu design problem, which is subject to contract deadlines and AI data center processing capacity.
    \item[2)] \textbf{Analytical discount elimination and scheduling reformulation:} We perform analytical discount elimination and reformulate the LLM workload scheduling to ensure the tractability of the optimization problem. We derive discount expressions from a given feasible monotone deferral menu and eliminate the discount variables. Moreover, we establish an equivalent cumulative scheduling formulation that reduces the LLM workload scheduling variables from $\mathcal O(IS^2)$ to $\mathcal O(IS)$ and constructively recovers the group-level LLM workload schedule.
    \item[3)] \textbf{Decomposition-based solution algorithm:} We utilize the Benders decomposition algorithm to tackle the joint optimization problem. We decompose the original optimization problem into a discrete contract menu design master problem and a continuous LLM workload scheduling subproblem. We use capacity-feasibility constraints and dual-problem-derived Benders cuts to coordinate the two problems.
    \item[4)] \textbf{Trace-based economic and computational evaluation:} Simulation experiments show that our proposed method increases the average hourly AI data center profit by 13.47\% over the Flat 50\%/24h benchmark across 12 workload scenarios under a fixed power profile. The largest tested instance, with a 168-hour optimization horizon and ten private LLM task types, solves in 0.245 s. The results also reveal how workload bursts and compensation expenditure affect the profitability of purchasing flexibility.
\end{itemize}

We organize the remainder of this paper as follows. Section~\ref{sec:2} reviews the related work. Section~\ref{sec:3} presents the system model. Section~\ref{sec:4} formulates the joint optimization problem and presents its transformation. Section~\ref{sec:5} introduces the proposed Benders decomposition algorithm. Section~\ref{sec:6} presents the experimental results and analysis. Lastly, Section~\ref{sec:7} concludes this paper.

\section{Related Works} \label{sec:2}

In this section, we review the related works on LLM inference scheduling and energy management, incentive mechanisms for data center flexibility, and pricing and contract design for AI services.

\subsection{LLM Inference Scheduling and Energy Management} \label{sec:2.1}
LLM inference scheduling must balance GPU utilization with individual request latency. The authors in~\cite{agrawal2024sarathi} divide prompt prefills into chunks and use stall-free batching to process them alongside ongoing decoding, improving GPU utilization while minimizing delays between output tokens. The authors in~\cite{zhong2024distserve} assign prefill and decoding to separate model instances and optimize resource allocation and parallelism to target time-to-first-token and time per output token, respectively. The authors in~\cite{sun2024llumnix} migrate live requests across model instances to balance load, reduce memory fragmentation, and accommodate different request priorities.

Heterogeneous latency requirements create opportunities to share computing capacity of LLM servers. The authors in~\cite{goel2026qoserve} use fine-grained quality-of-service classes, dynamic chunking, and hybrid prioritization to serve applications with different latency targets on shared infrastructure. The authors in~\cite{qiao2026conserve} use token-level admission, layer-wise preemption, and incremental key-value cache management to fill a serving engine's idle GPU capacity with offline tasks while meeting interactive LLM tasks' latency requirements.

Energy management studies adjust computing resources and operating states. The authors in~\cite{kakolyris2025throttllem} forecast batch sizes and key-value cache occupancy to guide request admission, GPU frequency scaling, and instance autoscaling, reducing energy use while meeting latency requirements. The authors in~\cite{stojkovic2025tapas} coordinate virtual machine placement, request routing, and instance configuration to meet facility cooling and power constraints. These studies use workload heterogeneity and resource allocation to improve AI data center utilization and energy efficiency under given service targets. In this paper, we design incentive mechanisms to encourage LLM users to grant execution flexibility for the AI data center. We then schedule capacity-constrained LLM tasks across different time slots to minimize the AI data center’s energy cost.

\subsection{Incentive Mechanisms for Data Center Flexibility} \label{sec:2.2}

Electricity market payments, provider cooperation, and user compensation can incentivize data center flexibility. The authors in~\cite{chen2021incentive} coordinate spatial load shifting with power system operations using optimal power flow and redistribute the resulting gains to align data center benefits with social welfare.

Cooperative mechanisms share gains to encourage voluntary participation. The authors in~\cite{lu2021aggregators} coordinate an aggregator's day-ahead electricity bids with data center workload scheduling and use Shapley values to compensate participating centers. The authors in~\cite{zhang2023retailers} coordinate demand response between electricity retailers and a distributed data center cluster and use Shapley values to distribute the resulting gains. The authors in~\cite{zhou2024energyaware} coordinate workload migration and cooling flexibility across geographically distributed data centers and use contribution-based Nash bargaining to cover coordination costs and share the remaining gains.

Prices also elicit flexibility directly from cloud users. The authors in~\cite{zhan2018extending} retain usage-based charges and optimize a common factor for logarithmic deadline rewards alongside workload scheduling. The authors in~\cite{zeng2024bilevel} incorporate cloud users' workload deferral and curtailment decisions into a bi-level planning model for data center siting, sizing, and operation under electricity-carbon markets. The authors in~\cite{chen2021truthful} design a truthful approximation auction that helps a colocation operator procure energy reductions toward an emergency demand response target when tenants privately know their reduction amounts and costs. In this paper, we use contract theory to screen private effective delay sensitivities of LLM users. Meanwhile, we jointly design the incentive mechanism and schedule LLM workloads.

\subsection{Pricing and Contract Design for AI Services} \label{sec:2.3}
Under information asymmetry, AI service contracts procure provider performance or screen users' valuations of generation quality and service latency. The authors in~\cite{wen2024diffusion} design latency-reward contracts for edge AI service providers with private model complexity and use prospect theory to capture clients' subjective valuations of uncertain service outcomes. The authors in~\cite{du2023aigenerated} offer quality-based rewards for sharing semantic information over device-to-device links, allowing users to reuse generated content. The authors in~\cite{liu2025contract} combine quality-dependent contract payments with contest prizes for semantic transmission effort in controllable image generation.

Inference markets price resource access and execution choices for deep neural network (DNN) inference. The authors in~\cite{li2026dynamic} jointly optimize pricing, multi-exit DNN partitioning, and resource allocation to maximize revenue under latency and accuracy requirements. The authors in~\cite{wu2026truthful} use a truthful double auction to match mobile devices' inference requests with computing and bandwidth resources and select feasible DNN partitions under the devices' maximum tolerable delays.

Two closely related directions address private time preferences and energy coordination. The authors in~\cite{mcdougall2026pricing} design LLM service menus for buyers with private willingness to pay, task volumes, and time preferences. They use hardware tiers and batching to differentiate latency and service costs, inducing buyers to self-select according to their delay sensitivity. The authors in~\cite{wang2026multitenant} coordinate battery operation for virtual power plant participation and pay tenants to adapt their inference models, accounting for inference accuracy and model-switching overhead alongside the benefits of grid support. In this paper, we jointly optimize contract menu design under information asymmetry and LLM workload scheduling based on the contract menu output. LLM workload scheduling spans time slots, making it challenging to schedule millions or even billions of LLM tasks.

\section{System Model} \label{sec:3}
\subsection{Basic Notations Illustration} \label{sec:3.1}
In this paper, we design a flexible contract menu, \{LLM service deferral, discount on the LLM service\}, for an AI data center over a fixed horizon. The contract menu design depends on predicted LLM workload arrivals, predicted energy profile trajectories, predicted day-ahead electricity prices, and LLM workload scheduling. For the sake of clarity, we utilize $\{n \mid n \in [N]\}$ to represent the set of $N$ elements, where $[N] = \{1, \cdots, N\}$. Moreover, we define $[x]_+ = \max \{x, 0\}$.

We use $\mathcal{S}=\{s \mid s \in [S]\}$ to represent the contract menu design horizon, where $S$ slots are considered, and each slot has a duration of $\Delta^{h}$ hours. We consider the AI data center installs $\bar{R}$ LLM model replicas, and each replica's token throughput per second is denoted by $\mu$. We use $\rm PUE$ to denote the AI data center's power usage effectiveness. The dynamic energy consumption of an LLM model replica is $e^{\rm{tok}}$, measured in joules per token. We use $p^{\rm{idle}}$ to represent the LLM model replica's idle power. We consider the predicted energy profile trajectories $\widehat E_s^{\rm PPA}$ and $\widehat E_s^{\rm PV}$, which denote power-purchase-agreement (PPA) delivery and campus photovoltaic (PV) supply, respectively. Both trajectories are given in kilowatt-hours per slot. The corresponding energy prices are denoted by $c^{\rm{PPA}}$ and $c^{\rm{PV}}$ \cite{du2026tokens}.

Lastly, we use $c_{s}$ to denote the day-ahead electricity price at slot $s$. We use $\mathcal{N}=\{n \mid n \in [N]\}$ to represent the predicted workload of LLM tasks over the contract menu design horizon. We use a four-tuple, $(a_n, x_{n}^{p}, x_{n}^{o}, \tau_{n})$, to describe each LLM task. $a_n$ indicates the LLM task's arrival slot. $x_{n}^{p}$ and $x_{n}^{o}$ denote the LLM task's input and output tokens. $\tau_n$ indicates the private information of the LLM task. In this paper, we consider $I$ types of LLM tasks in contract menu design, sorted by their effective delay sensitivities $0 \leq \lambda_1,\cdots, \leq \lambda_{I}$. Section \ref{sec:3.3} provides details on LLM task types. We use $\mathcal{I}=\{i \mid i \in [I]\}$ to indicate the set of LLM task types. We use type-$0$ to represent the immediately executed LLM task. Therefore, the type of the LLM task, $\tau_n$, is in the range of $\{0,1,\cdots,I\}$.

\subsection{AI Data Center Utility Function} \label{sec:3.2}
We model the AI data center's utility function as LLM service revenue minus energy cost. For the revenue of the LLM task $n$ brought to the AI data center, we define it as $B_n =\frac{r^{\rm p}x_n^{\rm p}+r^{\rm o}x_n^{\rm o}}{10^6}$, where $r^{\rm p}$ and $r^{\rm o}$ are in dollars per million tokens. Since millions and even billions of LLM tasks exist in the contract menu design horizon, we categorize the revenue of the LLM tasks as per their types. We use $\mathcal{N}_{i}$ to denote the set of type-$i$ LLM tasks, where $\mathcal{N}_{i} = \{n \mid n \in [N], \tau_n = i\}$. We define the revenue that type-$i$ LLM tasks bring to the AI data center as $B_{i} = \sum_{n \in \mathcal{N}_i} B_n$. Moreover, we define the total revenue from LLM tasks over the contract menu design as $B^{\rm{all}} = \sum_{i=0}^{I} {B_i}$.

Analogously, we categorize LLM task workloads by type and arrival slot. We use $\mathcal{N}_{s,i}$ to represent the set of type-$i$ LLM tasks while arriving at slot $s$, where $\mathcal{N}_{s,i} = \{n \mid n \in [N], a_n = s, \tau_n = i\}$. We utilize $m_{s,i}$ to indicate the workload of LLM task set $\mathcal{N}_{s,i}$, which is defined as $m_{s,i} = \sum_{n \in \mathcal{N}_{s,i}} {x_n}$. Notably, we use $x_n$ to represent the total tokens required by LLM task $n$, defined as $x_n = x_n^p + x_n^o$. 

For the AI data center's energy cost, we consider static and dynamic components. The static energy cost mainly comes from the PPA and campus assets; we define it as
\begin{equation}
    C^{\rm fixed}=\sum_{s\in\mathcal{S}}\left( c^{\rm PPA}\widehat E_s^{\rm PPA} + c^{\rm PV}\widehat E_s^{\rm PV}\right).
\end{equation}
The dynamic energy cost depends on the LLM workload and physical grid imports in each slot. Concretely, we define the physical grid imports as
\begin{equation}\label{eq:1}
    e_s(y)=\left[b_s+\alpha\sum_{i \in \mathcal{I}}\sum_{a \in \mathcal{S}} y_{a,i,s}\right]_+ ,
\end{equation}
where $b_s$ is the fixed electricity net demand of slot $s$ and $\alpha\sum_{i \in \mathcal{I}}\sum_{a \in \mathcal{S}} y_{a,i,s}$ denotes the energy required for processing LLM workload at slot $s$. We define $b_s$ as
\begin{equation}
    e^{\rm idle}+\alpha m_{s,0} -\widehat E_s^{\rm PPA}-\widehat E_s^{\rm PV}.
\end{equation}
Here, $e^{\rm idle}$ is the AI data center's idle energy consumption per slot, in kilowatt-hours per slot. We define it as $e^{\rm idle}=\frac{\operatorname{PUE}\,p^{\rm idle} \Delta^{\rm h}\bar R}{1\times10^3}$.
$\alpha$ denotes the dynamic token processing energy consumption for the AI data center, defined as $\alpha=\frac{\operatorname{PUE}\,e^{\rm tok}}{3.6\times10^6}$. $m_{s,0}$ is the immediate executed LLM workload at slot $s$. $y_{a,i,s}$ is the group workload processed at slot $s$. As noted above, millions or even billions of LLM tasks exist in the contract menu design horizon; for computational tractability, we group LLM tasks by arrival slot and type. Consequently, the contract menu-based LLM task scheduling in the subsequent section is at the group level.

In a nutshell, we define the utility function of the AI data center as
\begin{equation} \label{eq:2}
    B^{\rm all} - C^{\rm fixed} - \sum_{i \in \mathcal{I}} {B_i \delta_i} - \sum_{s \in \mathcal{S}}{c_s e_{s}(y)}.
\end{equation}
Notably, the third item is the discount cost of the AI data center for type-$i$ LLM tasks, where $\delta_i$ is the discount ratio of the type-$i$ contract.

\subsection{LLM Task Utility Function} \label{sec:3.3}
In this paper, we treat the delay sensitivity and LLM task value of the LLM user as hidden information for the AI data center, which hinders contract menu design. Therefore, we leverage contract theory \cite{li2023book, zhan2025learning, zhan2025distributionally}, a commonly used mathematical framework for designing incentive mechanisms under hidden information, to aid contract menu design. We use $\theta_{n}$ to denote the delay sensitivity for LLM task $n$.

We model the LLM task utility function as revenue from LLM task execution, the LLM task discount, the LLM task delay penalty, and the LLM task bill. We use $V_n$ to represent the LLM task value. We define the delay penalty of the LLM task \cite{mckerchar2009comparison} as
\begin{equation}
    f(d)=\frac{\kappa d\Delta^{\rm h}}{1+\kappa d\Delta^{\rm h}},
\end{equation}
where $\kappa > 0$ is a coefficient that adjusts the delay penalty, and $d$ is an integer describing the nominal maximum deferral in slots for the LLM task. Let $\mathcal{D} \subseteq \mathbb{Z}_{\geq 0}$ denote a nonempty finite set of candidate maximum deferrals for LLM tasks. We describe the LLM service deferral in the type-$i$ contract as
\begin{equation} \label{eq:3}
    D_i(z)=\sum_{d\in\mathcal D}d z_{i,d},
\end{equation}
where $z_{i,d}$ is a binary variable used in the contract menu design problem.

With the assumption that LLM task $n$ belongs to type-$i$, we define its utility function of choosing the contract item $i$ as
\begin{equation} \label{eq:4}
    \begin{aligned}
        \pi_{n,i} (i) = [1-\theta_{n}f(D_i)]V_n -B_n(1-\delta_i).
    \end{aligned}
\end{equation}
For an immediately executed LLM task, i.e., choosing the type-$0$ contract item, we define its utility function as $\pi_{n,i} (0) = V_n - B_n$.

To simplify the utility function of the LLM task, we define the normalized utility function as
\begin{equation} \label{eq:5}
    \frac{\pi_{n,i} (i) - \pi_{n,i} (0)}{B_n} = \delta_i - \frac{\theta_n V_n}{B_n}f(D_i).
\end{equation}
We define the delay-penalty coefficient as the effective delay sensitivity of LLM task $n$, i.e., $\lambda_n = \frac{\theta_n V_n}{B_n}$. As the notation defined in Section \ref{sec:3.1}, we consider $I$ types of contract and each one is denoted by $\{\lambda_i: (D_i, \delta_i)\}$. We define the normalized utility function of the LLM task as
\begin{equation}
    \hat{\pi}_{n,i}(i) = \delta_i - \lambda_{i} f(D_i).
\end{equation}

\section{Problem Formulation and Transformation} \label{sec:4}
In this section, we first formulate the original optimization problem in Section \ref{sec:4.1}. Next, for computational tractability, we reformulate the original optimization problem into a more tractable form in Section \ref{sec:4.2}.

\subsection{Original Problem Formulation} \label{sec:4.1}
In this paper, we consider the joint contract menu design and LLM workload scheduling over the optimization horizon. In the following sections, we articulate the optimization constraints and then formulate the optimization problem.

\subsubsection{Constraints of Contract Menu} \label{sec:4.1.1}
As specified in Section \ref{sec:3.3}, we use the effective delay sensitivity, $\lambda$, as the LLM task's private information. We categorize LLM tasks into $I$ types, each with an associated $\lambda_i$. We sort the LLM task types in nondecreasing order
\begin{equation} \label{eq:6}
    \lambda_1 \leq\cdots \leq \lambda_i \leq \cdots \leq \lambda_I.
\end{equation}

Notably, contract theory primarily considers three constraints: individual rationality (IR), incentive compatibility (IC), and monotonicity. Concretely, the IR constraint ensures the participating user has nonnegative utility, so we impose a constraint guaranteeing that the utility of each type of LLM task is greater than or equal to $0$. We define the IR constraint as
\begin{equation} \label{eq:7}
    \delta_i - \lambda_if(D_i) \geq 0, \quad \forall i \in \mathcal{I}.
\end{equation}

The IC constraint enforces self-disclosure, compelling the LLM user to select the contract item tailored to their current LLM task. We define the IC constraint as
\begin{equation} \label{eq:8}
    \delta_i - \lambda_if(D_i) \geq \delta_j - \lambda_if(D_j), \quad \forall i,j \in \mathcal{I}, i \neq j,
\end{equation}
which enables the type-$i$ LLM task to achieve the maximum utility when selecting the type-$i$ contract item.

The monotonicity constraint requires that the contract items be ordered monotonically. We define the monotonicity constraint as
\begin{equation} \label{eq:9}
    D_1 \geq \cdots \geq D_i \geq \cdots \geq D_I.
\end{equation}
We derive the monotonicity from Eqs. \eqref{eq:6}-\eqref{eq:8}. The specific derivation appears in \cite{li2023book}.

In addition to the IR, IC, and monotonicity constraints, we also need to consider the contract menu feasibility constraint and the auxiliary constraint used to derive the contract menu. We use the contract menu feasibility constraint to force the discount value, $\delta_i$, into a specific range, which is defined as
\begin{equation} \label{eq:10}
    0 \leq \delta_i \leq \delta^{\max}, \quad \forall i \in \mathcal{I}.
\end{equation}

Since we predefined the deferral candidates as $\mathcal{D}$, we use the auxiliary constraint to support contract menu design. Concretely, we use the binary constraint to indicate which deferral candidate is selected by type-$i$ contract item. Therefore, we define the auxiliary constraint as
\begin{equation} \label{eq:11}
    \sum_{d\in \mathcal{D}} z_{i,d} = 1, \quad z_{i,d} \in \{0,1\}, \quad \forall i \in \mathcal{I}.
\end{equation}
In summary, the contract menu constraints are \eqref{eq:3} and \eqref{eq:7}--\eqref{eq:11}.

\subsubsection{Constraints of LLM Workload Scheduling} \label{sec:4.1.2}
After deriving the contract menu, we need to schedule the LLM workload over the horizon according to the derived contract menu and the LLM task type. Notably, the contract menu derivation and the LLM workload scheduling are coupled. The contract menu influences LLM workload scheduling, while the scheduling results shape the contract menu.

As specified in Section \ref{sec:3.2}, we group LLM tasks in the horizon by type and arrival. Notably, we obtain the private type of LLM tasks as per their opted contract item. We consider LLM workload scheduling at the group level. We use the symbol $(a, i)$ to denote different LLM task groups, where $a$ indicates the LLM task arrival $a_n$ and $i$ denotes the private type of the LLM task $\lambda_i$. For LLM task group $(a,i)$, we define its effective scheduling deadline as
\begin{equation} \label{eq:12}
    d_{a,i}(z) = \min\{a+D_i(z),S\}.
\end{equation}
Here, $D_i(z)$ is the $i$-th contract item, which is determined by the auxiliary variable $z_{i,d}$. To ensure tractability of the contract menu design, we require LLM tasks to finish within the optimization horizon $S$. As per Eq. \eqref{eq:12}, we define the effective scheduling window of the LLM task group $(a, i)$ as $\mathcal{W}_{a, i}(z) = \{a, \cdots, d_{a, i}(z)\}$.

For constraints of the LLM workload scheduling variable $y_{a,i,s}$, we define them as
\begin{equation} \label{eq:13}
    \begin{aligned}
        &y_{a,i,s} \ge 0, \\
        &\sum_{s=1}^{S}y_{a,i,s}=m_{a,i},\\
        &y_{a,i,s}=0\quad\text{for }s\notin\mathcal W_{a,i}(z),\\
        &\sum_{i=1}^{I}\sum_{a=1}^{S}y_{a,i,s}\le r_s, \quad \forall a,s \in \mathcal{S}, i \in \mathcal{I}.
    \end{aligned}
\end{equation}
Here, $r_s=3600\Delta^{\rm h}\bar R\mu-m_{s,0}$ is the residual per-slot token capacity of the AI data center after executing LLM tasks that require immediate service. A feasible case requires $r_s\ge0$. The first constraint is non-negativity. The second constraint ensures the scheduled workload equals the arrival workload. The third constraint is the scheduling window constraint. The last constraint ensures the scheduled workload does not exceed the AI data center's capacity.
\subsubsection{Optimization Problem Formulation} \label{sec:4.1.3}
We aim to maximize the AI data center's utility over the optimization horizon by jointly optimizing contract menu design and LLM workload scheduling. We define the optimization problem as
\begin{equation} \label{eq:14}
    \begin{aligned}
        \text{(P0)}\quad\max_{z,\delta,y}\quad
        & B^{\rm all}-C^{\rm fixed}-\sum_{i=1}^{I} B_i\delta_i -\sum_{s=1}^{S} c_se_s(y)\\
        \mathrm{s.t.}\quad & \eqref{eq:3}, \eqref{eq:7}-\eqref{eq:11},\\
        & \eqref{eq:13}.
    \end{aligned}
\end{equation}
The first constraint group comes from the contract menu design. The second constraint group is from the LLM workload scheduling.

\subsection{Problem Transformation} \label{sec:4.2}
\subsubsection{Analytical Discount Elimination} \label{sec:4.2.1}
In this section, we eliminate the optimization variable $\delta$ and replace it with $z$. For the optimization problem P0, $B^{\rm all}-C^{\rm fixed}$ is a constant and does not affect the solution. Therefore, we can restate the optimization objective as
\begin{equation} \label{eq:15}
    \min_{z,\delta,y}\quad \sum_{i=1}^{I} B_i\delta_i + \sum_{s=1}^{S} c_se_s(y).
\end{equation}
Notably, we can use the optimization variable $z$ to represent $\delta$ and therefore eliminate the LLM service discount variable.
\begin{proposition}[Discount elimination and objective reformulation]\label{prop:discounts}
    For the optimal LLM service discount $\delta^{*}$ that satisfies all IR, IC, and cap constraints, i.e., \eqref{eq:7}, \eqref{eq:8}, and \eqref{eq:10}, we can derive it as
    \begin{equation} \label{eq:16}
        \begin{aligned}
            \delta_I^*&=\lambda_If(D_I),\\
            \delta_i^*&=\delta_{i+1}^*+\lambda_i\left(f(D_i)-f(D_{i+1})\right),\quad i<I,\\
            &=\lambda_if(D_i)+\sum_{j=i+1}^{I}(\lambda_j-\lambda_{j-1})f(D_j).
        \end{aligned}
    \end{equation}
    Here, by referring to \eqref{eq:3}, we set $f(D_i) = \sum_{d\in\mathcal{D}}{f(d)z_{i,d}}$. With Eq. \eqref{eq:16}, we can reformulate the contract menu related objective $\sum_{i=1}^{I} B_i\delta_i^*$ as
    \begin{equation} \label{eq:17}
        \sum_{i=1}^{I} B_i\delta_i^*(z)=\sum_{i=1}^{I}\sum_{d\in \mathcal{D}}{h_i f(d) z_{i,d}},
    \end{equation}
    where $h_i$ is defined as
    \begin{equation} \label{eq:18}
        h_i =\lambda_iB_i+
            \begin{cases}
            0,&i=1,\\
            (\lambda_i-\lambda_{i-1})\displaystyle\sum_{j=1}^{i-1}B_j,
            &i\ge2.
        \end{cases}
    \end{equation}
\end{proposition}
\begin{IEEEproof}
    Fix a contract menu $z$ and let $F_i=f(D_i)$ and $\Delta F_i=F_i-F_{i+1}$ for $i<I$. By \eqref{eq:9} and the monotonicity of $f$, we have $F_i\ge0$ and $\Delta F_i\ge0$. The IR and IC constraints are equivalent to
    \begin{equation}\label{eq:19}
        \begin{aligned}
            \delta_I &\ge \lambda_I F_I,\\
            \lambda_i\Delta F_i
            &\le \delta_i-\delta_{i+1}
            \le \lambda_{i+1}\Delta F_i,\quad i<I.
        \end{aligned}
    \end{equation}
    Necessity follows from type $I$'s IR and both IC inequalities for each adjacent pair. For sufficiency, summing the adjacent bounds from $i$ to $j-1$ and using $\lambda_i\le\lambda_k\le\lambda_j$ for $i\le k<j$ gives
    $\lambda_i(F_i-F_j)\le\delta_i-\delta_j\le\lambda_j(F_i-F_j)$ for $i<j$, which establishes IC in both directions. The adjacent lower bound and $(\lambda_{i+1}-\lambda_i)F_{i+1}\ge0$ give $\delta_i-\lambda_i F_i\ge\delta_{i+1}-\lambda_{i+1} F_{i+1}$. Thus type $I$'s IR implies IR for every type.

    Let $\bar\delta$ minimize $\sum_{i=1}^{I}B_i\delta_i$ over the capped feasible set, and let it have the smallest $\sum_{i=1}^{I}\delta_i$ among the minimizers. Such a vector exists because the feasible set is nonempty and compact.

    Suppose for contradiction that type $I$'s IR bound or an adjacent lower IC bound is slack at $\bar\delta$. Then $\varepsilon_k>0$ for some $k\in\{1,\ldots,I\}$, where
    \begin{equation}
        \varepsilon_k=
        \begin{cases}
            \bar\delta_k-\bar\delta_{k+1}-\lambda_k\Delta F_k,& k<I,\\
            \bar\delta_I-\lambda_I F_I,& k=I.
        \end{cases}
    \end{equation}
    For index $k$, reduce the first $k$ discounts by the slack $\varepsilon_k$ to obtain
    \begin{equation}
        \tilde\delta_i=
        \begin{cases}
            \bar\delta_i-\varepsilon_k,& i\le k,\\
            \bar\delta_i,& i>k.
        \end{cases}
    \end{equation}
    The resulting terminal discount and adjacent differences satisfy
    \begin{equation}
        \begin{aligned}
            \tilde\delta_I
            &=
            \begin{cases}
                \lambda_I F_I,& k=I,\\
                \bar\delta_I,& k<I,
            \end{cases}\\
            \tilde\delta_i-\tilde\delta_{i+1}
            &=
            \begin{cases}
                \lambda_i\Delta F_i,& i=k,\\
                \bar\delta_i-\bar\delta_{i+1},& i\ne k,
            \end{cases}
            \quad i<I.
        \end{aligned}
    \end{equation}
    These values satisfy \eqref{eq:19}. By IR and the discount reduction, $0\le\lambda_i F_i\le\tilde\delta_i\le\bar\delta_i\le\delta^{\max}$ for every $i$, so $\tilde\delta$ is feasible. Therefore, the existence of $\tilde\delta$ contradicts the choice of $\bar\delta$. Type $I$'s IR and every adjacent lower IC bound are tight, giving the recursion in \eqref{eq:16}.

    Substituting \eqref{eq:16} into the expenditure and collecting terms with the same $F_j$ gives
    \begin{equation}
        \begin{aligned}
            \sum_{i=1}^{I}B_i\delta_i^*
            &=\sum_{i=1}^{I}\lambda_iB_iF_i
            +\sum_{j=2}^{I}(\lambda_j-\lambda_{j-1})F_j
              \sum_{i=1}^{j-1}B_i\\
            &=\sum_{i=1}^{I}h_iF_i
            =\sum_{i=1}^{I}\sum_{d\in\mathcal D}h_if(d)z_{i,d}.
        \end{aligned}
    \end{equation}
    This gives \eqref{eq:17} with the coefficients in \eqref{eq:18}.
\end{IEEEproof}

By using the Proposition \ref{prop:discounts}, we can transform the optimization objective from \eqref{eq:15} to
\begin{equation} \label{eq:20}
    \min_{z,y}\quad \sum_{i=1}^{I}\sum_{d\in \mathcal{D}}{h_i f(d) z_{i,d}} + \sum_{s=1}^{S} c_se_s(y).
\end{equation}
Moreover, with \eqref{eq:16}, we can reformulate the discount cap constraint as
\begin{equation} \label{eq:21}
    \lambda_1f(D_1)+\sum_{i=2}^{I}(\lambda_i-\lambda_{i-1})f(D_i) \le\delta^{\max}.
\end{equation}
The lower bound of the discount constraint is automatically satisfied since all items in \eqref{eq:21} are nonnegative.

\subsubsection{Cumulative Scheduling and Constructive Recovery} \label{sec:4.2.2}
The LLM workload scheduling variable $y_{a, i, s}$ has three dimensions, which could yield tens or hundreds of thousands of optimization variables. Consequently, we reduce one dimension of the scheduling variable by using cumulative scheduling to ensure the tractability of the optimization problem.

Specifically, we define the cumulative arrivals as
\begin{equation} \label{eq:22}
    A_i(s)=\sum_{a=1}^{s}m_{a,i}, \quad s \in \mathcal{S},
\end{equation}
where $m_{a,i}$ describes the number of type-$i$ LLM tokens arrive at slot $a$. $A_i(s)$ denotes the cumulative number of type-$i$ LLM tokens arrive through slot $s$. With \eqref{eq:22}, we define
\begin{equation} \label{eq:23}
    A_i(0)=0, \quad A_i(S) = M_i,
\end{equation}
where $M_i$ indicates the total number of type-$i$ LLM tokens in the optimization horizon.

To achieve a feasible cumulative group schedule plan, we define
\begin{equation} \label{eq:24}
    v_{i,s}=\sum_{a=1}^{S}y_{a,i,s}.
\end{equation}
Here, $v_{i,s}$ is the cumulative LLM workload scheduling variable, indicating the number of type-$i$ LLM tasks scheduled in slot $s$. We use it to replace the optimization variable $y_{a, i, s}$, significantly reducing the number of optimization variables. Similar to \eqref{eq:23}, we define some auxiliary equations for $v_{i,s}$ as
\begin{equation} \label{eq:25}
    V_i(s)=\sum_{t=1}^{s}v_{i,t},\quad V_i(S) = M_i,\quad  V_i(0)=0.
\end{equation}
Here, $V_i(s)$ indicates the cumulative type-$i$ token workload executed through slot $s$. The numerical implementation uses $V_i(s)$ directly and recovers $v_{i,s}=V_i(s)-V_i(s-1)$, preserving the equivalent constraints with a sparse scheduling matrix.

With Eqs. \eqref{eq:22}--\eqref{eq:25}, we can derive the following proposition that equivalently reformulates the LLM workload scheduling constraints \eqref{eq:13} expressed in $v_{i,s}$.
\begin{proposition}[Cumulative scheduling constraints and group workload scheduling recovery] \label{prop:constraint}
    Fix a contract menu $z$ and therefore fix every $D_i$ and $d_{a,i}=\min\{a+D_i,S\}$, we can equivalently reshape \eqref{eq:13} as
    \begin{equation} \label{eq:26}
        \begin{aligned}
            &v_{i,s}\ge0,\quad \sum_i v_{i,s}\le r_s,\\
            &V_i(s)\ge A_i(s-D_i),\quad V_i(s)\le A_i(s),\\
            &V_i(S)=M_i, \quad \forall i \in \mathcal{I}, s \in \mathcal{S}.
        \end{aligned}
    \end{equation}
    Moreover, whenever the constraint \eqref{eq:26} holds, we can derive a specific group-level LLM workload allocation satisfying \eqref{eq:13} as
    \begin{equation} \label{eq:27}
        \begin{aligned}
            y_{a,i,s}=\bigl[&\min\{A_i(a),V_i(s)\}\\
            &-\max\{A_i(a-1),V_i(s-1)\}\bigr]_+.
        \end{aligned}
    \end{equation}
\end{proposition}
\begin{IEEEproof}
    Fix a contract menu $z$ and set $A_i(t)=0$ for $t\le0$. Let $y$ satisfy \eqref{eq:13}, and obtain $v$ from \eqref{eq:24}. Since each group allocation is nonnegative and the total workload in slot $s$ is at most $r_s$, we have $v_{i,s}\ge0$ and $\sum_i v_{i,s}\le r_s$. By slot $s$, only groups with $a\le s$ can have received service, and all groups with $a\le s-D_i$ must have finished. Therefore,
    \begin{equation}
        A_i(s-D_i)\le V_i(s)\le A_i(s).
    \end{equation}
    Since every group is fully served by the end of the horizon, $V_i(S)=\sum_{a=1}^{S}m_{a, i}=M_i$. Thus $v$ satisfies \eqref{eq:26}.

    Conversely, let $v$ satisfy \eqref{eq:26}. For each type $i$, we use the interval $\mathcal A_{a,i}=(A_i(a-1),A_i(a)]$ to represent the workload arriving in slot $a$ and $\mathcal V_{i,s}=(V_i(s-1),V_i(s)]$ to represent the workload executed in slot $s$. Both cumulative quantities are nondecreasing from $0$ to $M_i$, so the intervals in each family are disjoint and cover $(0, M_i]$. Equation \eqref{eq:27} gives the length of the overlap between $\mathcal A_{a, i}$ and $\mathcal V_{i,s}$. Hence $y_{a,i,s}\ge0$, and summing the overlap lengths gives
    \begin{equation}
        \begin{aligned}
            \sum_{s=1}^{S}y_{a,i,s} &= A_i(a)-A_i(a-1)=m_{a,i},\\
            \sum_{a=1}^{S}y_{a,i,s} &= V_i(s)-V_i(s-1)=v_{i,s}.
        \end{aligned}
    \end{equation}
    The first identity ensures that each group fully executes its workload. The second gives the slot capacity bound $\sum_{i,a}y_{a,i,s}=\sum_i v_{i,s}\le r_s$.

    If $s<a$, then $V_i(s)\le A_i(s)\le A_i(a-1)$. If $s>d_{a,i}$, then $d_{a,i}=a+D_i<S$, and $V_i(s-1)\ge A_i(s-1-D_i)\ge A_i(a)$. In both cases, the two intervals are disjoint, so $y_{a, i, s}=0$. Therefore, \eqref{eq:27} recovers a group-level schedule that satisfies \eqref{eq:13} and aggregates to $v$. Since the grid imports in \eqref{eq:1} depend on this per-slot workload, the recovery also preserves the energy cost.
\end{IEEEproof}
For clarity, we use
\begin{equation} \label{eq:28}
    H_{i,s}(z)=\sum_{d\in \mathcal{D}}{A_i (s-d) z_{i,d}}
\end{equation}
to express $A_i (s - D_i)$.

\subsubsection{Transformed Optimization Problem Formulation} \label{sec:4.2.3}
As per the reformulated optimization objective and constraints in Sections \ref{sec:4.2.1} and \ref{sec:4.2.2}, we reformulate the optimization problem as
\begin{equation} \label{eq:29}
    \begin{aligned}
        \text{(P1)}\quad \min_{z,v,g}\quad
        &\sum_{i=1}^{I}\sum_{d\in \mathcal{D}}{h_i f(d) z_{i,d}}+\sum_{s =1} ^{S} c_sg_s\\
        \mathrm{s.t.}\quad& \eqref{eq:9}, \eqref{eq:11}, \eqref{eq:21},\\
        &\eqref{eq:26},\\
        &g\ge0,\\
        &b_s+\alpha\sum_{i \in \mathcal{I}} v_{i,s}-g_s\le0.
    \end{aligned}
\end{equation}
Here, the first constraint group is for the contract menu variable $z$. The original IR and IC constraints are automatically satisfied by the optimal discount variable $\delta^{*}$. The second constraint group is for the cumulative LLM workload scheduling. We introduce the auxiliary variable $g$ to eliminate the $[\cdot]_+$ term in the objective function. The third and fourth constraints are the associated auxiliary constraints.

\section{Proposed Algorithm} \label{sec:5}
\subsection{Problem Analysis and Decompose} \label{sec:5.1}
The optimization problem P1 stated in \eqref{eq:29} includes the binary variable $z$ and continuous variables $v$ and $g$. Therefore, P1 is a mixed-integer linear programming (MILP) problem. To solve it, we propose using the Benders decomposition algorithm \cite{benders}. Specifically, we split P1 into a subproblem for LLM workload scheduling and a master problem for contract menu design.

\subsubsection{Subproblem Formulation} \label{sec:5.1.1}
Two objectives in P1 are separable, especially when we fix the contract menu variable $z$. For a master candidate $\bar{z}$, we define the subproblem of P1 as
\begin{equation} \label{eq:30}
    \begin{aligned}
        \mathrm{SP}(\bar z):\quad \min_{v,g\ge0}\quad&\sum_{s=1}^{S} c_sg_s\\
        \mathrm{s.t.}\quad
        &V_i(s)\ge H_{i,s}(\bar z),\\
        &V_i(s)\le A_i(s),\\
        &V_i(S)=M_i,\\
        &\sum_{i\in\mathcal{I}} v_{i,s}\le r_s,\\
        &b_s+\alpha\sum_{i \in \mathcal{I}} v_{i,s}-g_s\le0.
    \end{aligned}
\end{equation}

To obtain an effective lower bound for the master problem, we need to derive the Lagrangian dual formulation of the SP problem. Specifically, we assign nonnegative Lagrangian multipliers $\nu_{i,s}$ to the constraint $V_i(s)-A_i(s)\le0$, $\beta_{i,s}$ to the constraint $H_{i,s}(\bar z)-V_i(s)\le0$, $\rho_s$ to the capacity constraint $\sum_{i\in \mathcal{I}}v_{i,s} - r_s \leq 0$, and $\theta_s$ to the energy inequality $b_s+\alpha\sum_i v_{i,s}-g_s\le0$. We assign the free Lagrangian multiplier $\varphi_i$ to the constraint $M_i-\sum_s v_{i,s}=0$. For $u=(\varphi,\nu,\beta,\rho,\theta)$, we define the objective function of the dual formulation as
\begin{equation} \label{eq:31}
    \ell_u(z)=a(u)+\sum_{i \in \mathcal{I}}\sum_{d \in \mathcal{D}} w_{i,d}(u)z_{i,d}.
\end{equation}
Here, we define the function $a(u)$ as
\begin{equation} \label{eq:32}
    \begin{aligned}
        a(u)&=\sum_{i \in \mathcal{I}}M_i\varphi_i-\sum_{i=1}^{I} \sum_{s=1}^{S-1} \nu_{i,s}A_i(s)\\
        &\quad-\sum_{s\in \mathcal{S}}\rho_sr_s+\sum_{s \in \mathcal{S}}\theta_sb_s.
    \end{aligned}
\end{equation}
We define the function $w_{i,d}(u)$ as
\begin{equation} \label{eq:33}
    w_{i,d}(u)=\sum_{s=1}^{S-1}\beta_{i,s}A_i(s-d).
\end{equation}
Eqs. \eqref{eq:31}--\eqref{eq:33} are intermediate results of the Lagrangian dual formulation of the SP problem. We define the dual formulation of the SP problem as
\begin{equation} \label{eq:34}
    \begin{aligned}
    \mathrm{DSP}(\bar z):\quad \max_u\quad&\ell_u(\bar z)\\
    \mathrm{s.t.}\quad
    &\varphi_i+\sum_{s=t}^{S-1}(\beta_{i,s}-\nu_{i,s}) \le\rho_t+\alpha\theta_t,\\
    &\nu\ge0, \beta\ge0, \rho \geq 0,\\
    &0 \leq \theta_s \leq c_s.
    \end{aligned}
\end{equation}
The first constraints hold for every type and slot $t$, and the sum is empty at $t=S$. Notably, since the primal problem SP is a feasible and bounded linear programming (LP) problem, strong duality holds.

\subsubsection{Master Problem Formulation} \label{sec:5.1.2}
To prevent the contract menu from rendering the subproblem infeasible, we consider adding the following constraint to the master problem
\begin{equation} \label{eq:35}
    \sum_{i\in\mathcal{I}}\sum_{d \in \mathcal{D}}K_{i,d}^{p,q}z_{i,d}\le\sum_{s=p}^{q}r_s,
\qquad1\le p\le q\le S.
\end{equation}
Here, we define $K_{i,d}^{p,q}$ as
\begin{equation} \label{eq:36}
    K_{i,d}^{p,q}=
    \begin{cases}
        [A_i(q-d)-A_i(p-1)]_+,&q<S,\\
        M_i-A_i(p-1),&q=S.
    \end{cases}
\end{equation}
The coefficient $K_{i,d}^{p,q}$ measures the type-$i$ workload that can be processed only in slots $p$ to $q$ when deferral $d$ is selected. These coefficients check whether those slots have enough capacity to process the required workload across all types.

Moreover, we use $\mathcal{C}$ to store the affine functions obtained from the tackled DSP problem. We utilize $\ell^{(0)}(z)$ to represent the initial cut function for the master problem. Upon this, we define the master problem as
\begin{equation} \label{eq:37}
    \begin{aligned}
        \mathrm{MP}(\mathcal C):\quad\min_{z,\eta}\quad&\sum_{i=1}^{I}\sum_{d\in \mathcal{D}}{h_i f(d) z_{i,d}}+\eta\\
        \mathrm{s.t.}\quad& \eqref{eq:9}, \eqref{eq:11}, \eqref{eq:21}, \eqref{eq:35},\\
        &\eta\ge\ell^{(0)}(z),\\        &\eta\ge\ell(z),\quad\ell\in\mathcal C.
    \end{aligned}
\end{equation}
For the first constraint group, we add constraint \eqref{eq:35} to ensure the contract menu makes the subproblem feasible. The second constraint is the initial Benders cut, and the third constraint is the Benders cuts from solving the DSP problems.
\subsection{Benders Decomposition Algorithm} \label{sec:5.2}
\subsubsection{Algorithm Initialization}\label{sec:5.2.1}
To run the algorithm, we first solve the MP problem \eqref{eq:37} to obtain an initial contract menu $z$ for the DSP problem \eqref{eq:34}. In light of the objective of the SP problem, which is defined as $\sum_{s=1}^{S} {c_s [b_s + \alpha \sum_{i=1}^{I}v_{i,s}]_+}$, we define the lower bound of the objective as the initial cut for the master problem. Specifically, since $\alpha \geq 0$ and $v_{i,s} \geq 0$, we can derive $[b_s + \alpha \sum_{i=1}^{I}v_{i,s}]_+] \geq [b_s]_+$. Therefore, we define the initial cut for the master problem, i.e., the lower bound of the SP problem
\begin{equation} \label{eq:38}
    \ell^{(0)} (z) = \sum_{s=1}^{S} {c_s [b_s]_+}.
\end{equation}

In the first iteration of the MP solution, the cut set $\mathcal{C}$ is empty, and we use only \eqref{eq:38} as the Benders cut to solve the MP problem. After solving the MP problem, we use the derived contract menu $z^{(0)}$ to address the DSP problem \eqref{eq:34} and obtain the new Benders cut for the next iteration.

\begin{algorithm}[t]
\caption{Joint contract design and LLM workload schedule}
\label{alg:benders}
\KwIn{LLM tasks $\mathcal{N}$; model and energy trajectories; tolerance parameter $\epsilon_{\rm abs}$.}
\KwOut{Contract menu $\{D_i, \delta_i \mid i \in \mathcal{I}\}$, group level schedule plan $y_{a,i,s}$, grid imports $e$, and the AI data center profit $\Pi$.}
Aggregate tasks and precompute the model coefficients\;
\lIf{exist $r_s<0$}{\Return infeasible}
Define the initial cut $\ell^{(0)}(z)$ via \eqref{eq:38}\;
Set $\mathcal C\gets\varnothing$ \tcp*{no subproblem-generated cuts}
Initialize master \eqref{eq:37} with $\eta\ge\ell^{(0)}(z)$\;
Initialize $\mathrm{LB}\gets-\infty$, $\mathrm{UB}\gets+\infty$,
and no incumbent\;
\While{$\mathrm{UB}-\mathrm{LB} > \epsilon_{\rm abs}$}{
  Solve $\mathrm{MP}(\mathcal C)$ in \eqref{eq:37}
  for $(\bar z,\bar\eta)$\;
  \lIf{the master is infeasible}{\Return infeasible}
  $\mathrm{LB}\gets L(\bar z)+\bar\eta$\;
  \lIf{$\mathrm{UB}-\mathrm{LB} \le \epsilon_{\rm abs}$}{\Break}
  $(\bar v,\bar Q,\ell_{\rm new})\gets$
  Algorithm~\ref{alg:evaluate}$(\bar z)$\;
  \If{$L(\bar z)+\bar Q<\mathrm{UB}$}{
    $\mathrm{UB}\gets L(\bar z)+\bar Q$\;
    $(\hat z,\hat v)\gets(\bar z,\bar v)$\;
  }
  $\mathcal C\gets\mathcal C\cup\{\ell_{\rm new}\}$
  \tcp*{retain this cut for the next master}
}
Recover contract menu and schedule plan using Algorithm~\ref{alg:recover}\;
\Return $(D,\delta,y,e,\Pi)$\;
\end{algorithm}

\subsubsection{Algorithm Illustration} \label{sec:5.2.2}
In this section, we present the algorithm that jointly solves the master problem and the subproblem in Algorithm \ref{alg:benders}. We then describe the details, inputs, execution, stopping rule, and complexity analysis of Algorithm \ref{alg:benders}.

To run the algorithm, we need inputs on LLM tasks, predicted energy profile trajectories, and the convergence tolerance parameter. Notably, we can obtain the types of LLM tasks by observing their selected contract item, i.e., via the self-disclosure property of contract theory. Moreover, the algorithm also takes other model-related parameters as input, such as the prices of different energy assets.

In Algorithm \ref{alg:benders}, we start with LLM task aggregation and coefficient calculation, since we schedule LLM tasks at the group level (Line 1). For LLM task aggregation, we first group LLM tasks by arrival slot and type, obtaining the scheduling variable $y_{a, i,s}$. Next, to further reduce the number of optimization variables, we aggregate all type-$i$ LLM tasks that execute in slot $s$ to obtain the cumulative scheduling variable $v_{i,s}$. For the coefficient calculation, we primarily calculate $A$ and $V$ via Eqs. \eqref{eq:22} and \eqref{eq:25}.

Next, we perform checks and initialize the algorithm (Lines 2-6). Specifically, we check the AI data center capacity in line 2. Next, we initialize the Benders cut $\ell^{(0)}$ and the master problem in lines 2-5. To ensure convergence, we set two variables, LB and UB, to the lower bound of problem P1 and its upper bound.

\begin{algorithm}[t]
\caption{Contract menu evaluation and Benders cut generation}
\label{alg:evaluate}
\KwIn{Candidate contract menu $\bar z$;
fixed coefficients $A,M,r,b,c,\alpha$ and candidate deferral set $\mathcal D$
from Algorithm~\ref{alg:benders}.}
\KwOut{Optimal service $\bar v$, energy cost $\bar Q$, and affine cut function $\ell_{\rm new}$.}
Fix the contract menu at $\bar z$ and compute $H(\bar z)$ using \eqref{eq:28}\;
Solve $\mathrm{SP}(\bar z)$ in \eqref{eq:30} to obtain
optimal cumulative scheduling plan $\bar v$ and objective value $\bar Q$\;
Solving the DSP problem in \eqref{eq:34} to acquire $\bar{u}$\;
Compute the intercept $a(\bar u)$ and coefficients
$w_{i,d}(\bar u)$ via \eqref{eq:32} and \eqref{eq:33}\;
Define $\ell_{\rm new}(z)\gets
a(\bar u)+\sum_{i,d}w_{i,d}(\bar u)z_{i,d}$\;
\Return $(\bar v,\bar Q,\ell_{\rm new})$\;
\end{algorithm}

Subsequently, we conduct the algorithm iteration to solve the master and subproblem (Lines 7-18). Before illustrating the algorithm iteration, we define the stopping condition of the iteration as $\mathrm{UB}-\mathrm{LB} \le \epsilon_{\rm abs}$. Here, $\epsilon_{\rm abs}$ is the tolerance parameter for checking the algorithm's convergence. In lines 8-10, we tackle the master problem MP and set the lower bound LB as the objective of the MP. For convenience, we set $L(z) = \sum_{i=1}^{I}\sum_{d\in \mathcal{D}}{h_i f(d) z_{i,d}}$.
Note that the LB and UB updates trigger the algorithm's convergence check (line 11). In line 12, we leverage the candidate contract menu $\bar{z}$ to solve the subproblem SP and its dual form DSP, i.e., running Algorithm \ref{alg:evaluate}. By addressing the SP problem, we can obtain the candidate cumulative scheduling plan $\bar{v}$ and the objective $\bar{Q}$. Here, we define $\bar{Q}$ as $\sum_{s=1}^{S} c_s g_s$, which is also for convenience. By solving the DSP problem, we obtain a new Benders cut for the master problem. In lines 13-16, we update the upper bound UB, the stored contract menu, and the cumulative scheduling plan. In line 17, we add the newly generated Benders cut into the cut set $\mathcal{C}$.

Lastly, we recover the contract menu and the group-level scheduling plan via Algorithm \ref{alg:recover} (Line 19). Specifically, we recover the contract menu $\{D_i, \delta_i \mid i \in \mathcal{I}\}$ from the variable $z$ via Eqs. \eqref{eq:3} and \eqref{eq:16}. We recover the group-level scheduling plan $y_{a, i,s}$ via Eqs. \eqref{eq:26} and \eqref{eq:27}. We obtain the AI data center profit via the derived contract menu and the scheduling plan, i.e., $\hat\Pi=B^{\rm all}-C^{\rm fixed}-L(\hat z)-\hat q$.

\begin{algorithm}[!t]
\caption{Contract menu and schedule recovery}
\label{alg:recover}
\KwIn{Converged contract menu and schedule plan $(\hat z,\hat v)$ and loss bounds $(\mathrm{LB},\mathrm{UB})$ from Algorithm~\ref{alg:benders}; fixed model data.}
\KwOut{Deferrals $\hat D$, discounts $\hat\delta$, group schedule
$\hat y$, grid imports $\hat e$, and AI data center profit $\hat\Pi$.}
Decode $\hat D$ from $\hat z$ using \eqref{eq:3}\;
Recover $\hat\delta_i$ by using \eqref{eq:16}\;
Form cumulative service $\hat V$ from $\hat v$ using
\eqref{eq:25}, starting with $\hat V_i(0)=0$\;
Recover $\hat y$ from $A$ and $\hat V$ using
\eqref{eq:27}\;
Compute physical grid imports $\hat e$ from $\hat y$
using \eqref{eq:1}\;
Compute the energy cost $\hat q\gets\sum_s c_s\hat e_s$\;
Compute achieved profit $\hat\Pi$ from $L(\hat z)$ and
$\hat q$\; 
\Return $(\hat D,\hat\delta,\hat y,\hat e,\hat\Pi)$\;
\end{algorithm}

\textbf{Algorithm complexity analysis:} For Algorithm~\ref{alg:benders}, we use $J=|\mathcal D|$ to denote the number of deferral candidates and $T$ to denote the number of master problem solves. Concretely, the LLM task aggregation and coefficient calculation require $\mathcal O(N+IJS^2)$ operations. For each iteration, the SP and DSP problems contain $\mathcal O(IS)$ variables and constraints. We use $\mathcal T_{\rm LP}(I, S)$ to represent their combined solving complexity. To compute the coefficients of the new Benders cut, Algorithm~\ref{alg:evaluate} requires $\mathcal O(\mathcal T_{\rm LP}(I, S)+ISJ)$ operations. Moreover, after obtaining $k$ Benders cuts, the master problem contains $IJ$ binary variables, one continuous variable, and $\mathcal O(I+S^2+k)$ constraints. We denote its solving complexity by $\mathcal T_{\rm MP}(k)$.

Lastly, recovering the contract menu and the group-level scheduling plan requires $\mathcal O(IJ+IS^2)$ operations. Therefore, we derive the overall complexity of Algorithm~\ref{alg:benders} as
\begin{equation}\label{eq:40}
\begin{aligned}
\mathcal O\Bigl(&N+IJS^2+IS^2 +\sum_{k=0}^{T-1}\mathcal T_{\rm MP}(k)\\
&+T[\mathcal T_{\rm LP}(I,S)+ISJ]\Bigr).
\end{aligned}
\end{equation}
Notably, cumulative scheduling reduces the scheduling optimization variables from $\mathcal O(IS^2)$ to $\mathcal O(IS)$, while the number of LLM tasks $N$ only affects task aggregation.

\section{Experimental Results and Analysis} \label{sec:6}
In this section, we commence with the experimental configurations and benchmarks in Section~\ref{sec:6.1}. Next, we analyze the contract menus under varying conditions in Section~\ref{sec:6.2}. For RQ1, Section~\ref{sec:6.3} evaluates the economic performance under different LLM workload scenarios, power profiles, and immediate service shares. For RQ2, Section~\ref{sec:6.4} examines the economic performance over longer horizons and the computational scalability of our proposed method. Lastly, Section~\ref{sec:6.5} uses a representative day to illustrate the workload scheduling and profit comparison.

\subsection{Configurations and Benchmarks}\label{sec:6.1}
In this paper, we leverage BurstGPT data \cite{wang2025burstgpt} to obtain LLM workload scenarios and CAISO \cite{caiso_oasis, caiso_oasis_api, caiso_supply} to acquire power profiles. LLM workload scenarios provide data value settings of $\{N, a_n, x_n^p, x_n^o, \tau_n\}$. Notably, each power profile includes the day-ahead electricity price, campus PV supply trajectory, and the PPA delivery trajectory. We select 12 LLM workload scenarios and 12 power profiles. Power profile provides data value settings of $\{\widehat E_s^{\rm PPA}, \widehat E_s^{\rm PV}\}$ and $\{c _s, c^{\rm{PPA}}, c^{\rm{PV}}\}$. We label the LLM workload scenarios R01-R12 and the power profiles D01-D12. If no other specification is given, we utilize the LLM workload R05-D333 and power profile D02 as default. We set the slot duration to $\Delta^{h} = 0.25$ hours and the optimization horizon to 24 hours, so $S=96$. We consider $I=8$ LLM task types, and the effective delay sensitivity of each type, $\lambda_i$, is uniformly spaced in $[0.1, 2.5]$. We assume the type-$0$ LLM task, i.e., immediate execution LLM tasks, accounts for 50\% by default. We assume other LLM task types, from type-$1$ to type-$8$, are randomly distributed. We consider the deferral set for contract design $\mathcal{D} = \{1, 2, 3, 4, 8,\cdots,96\}$. We set the convergence tolerance parameter $\epsilon_{\rm abs} = 0.01$. We assume all LLM tasks request the QWen 2.5 72B model. For clarity, we present other parameter value settings in Table \ref{tab:experimental_settings} \cite{du2026tokens, openrouter_qwen, wiser2024wind}.

To assess the performance of our proposed method, we compare it with the following benchmarks:
\begin{enumerate}
    \item [1)] \textbf{Immediate}: This baseline processes all LLM tasks as they arrive and applies zero discount to LLM tasks. This method is also the default plan in the current LLM service.

    \item [2)] \textbf{Flat 50\% $\backslash$ 24h} \cite{openai2026batch, anthropic2026batch}: This method applies a 50\% discount to LLM tasks if they choose to complete them within 24 hours. Otherwise, LLM tasks execute immediately without any discount. The LLM task scheduling method applied to this benchmark is the same as our proposed method.
\end{enumerate}
We evaluate the AI data center's profit, discount expenditure, and day-ahead electricity cost. Financial metrics are reported in USD/h. We conduct all simulation experiments in Python 3.11.5 with NumPy 1.26.3 and SciPy 1.11.4 on an AMD Ryzen 5 7640HS processor with twelve logical CPUs.

\begin{table}[t]
\centering
\caption{Simulation parameter value settings.}
\label{tab:experimental_settings}
\footnotesize
\setlength{\tabcolsep}{2pt}
\renewcommand{\arraystretch}{1.08}

\begin{tabularx}{\columnwidth}{
    @{}
    >{\raggedright\arraybackslash}p{0.50\columnwidth}
    c
    >{\raggedleft\arraybackslash}X
    @{}
}
\toprule
\textbf{Parameter} & \textbf{Symbol} & \textbf{Value} \\
\midrule

\multicolumn{3}{c}{\textbf{AI data center}} \\
\addlinespace[1pt]
No. of LLM model replicas & $\bar R$ & 4,096 \\
Replica token throughput& $\mu$ & 1,000 tokens/s \\
PUE & $\mathrm{PUE}$ & 1.1 \\
Energy per token & $e^{\mathrm{tok}}$ & 1.4 J/token \\
Idle power & $p^{\mathrm{idle}}$ & 260 W/replica \\
PPA cost & $c^{\mathrm{PPA}}$ & 0.06 USD/kWh \\
PV cost & $c^{\mathrm{PV}}$ & 0 USD/kWh \\
\midrule
\multicolumn{3}{c}{\textbf{LLM task \& Contract Menu}} \\
\addlinespace[1pt]
Input token price & $r^{\mathrm p}$ & 0.36 USD/$10^6$ tokens \\
Output token price & $r^{\mathrm o}$ & 0.40 USD/$10^6$ tokens \\
Delay curvature & $\kappa$ & $0.25\,\mathrm{h}^{-1}$ \\
Discount cap & $\delta^{\max}$ & 50\% \\
\bottomrule
\end{tabularx}
\end{table}

\subsection{Contract Menu Analysis} \label{sec:6.2}
\begin{figure}
    \centering
    \includegraphics[width=1\linewidth]{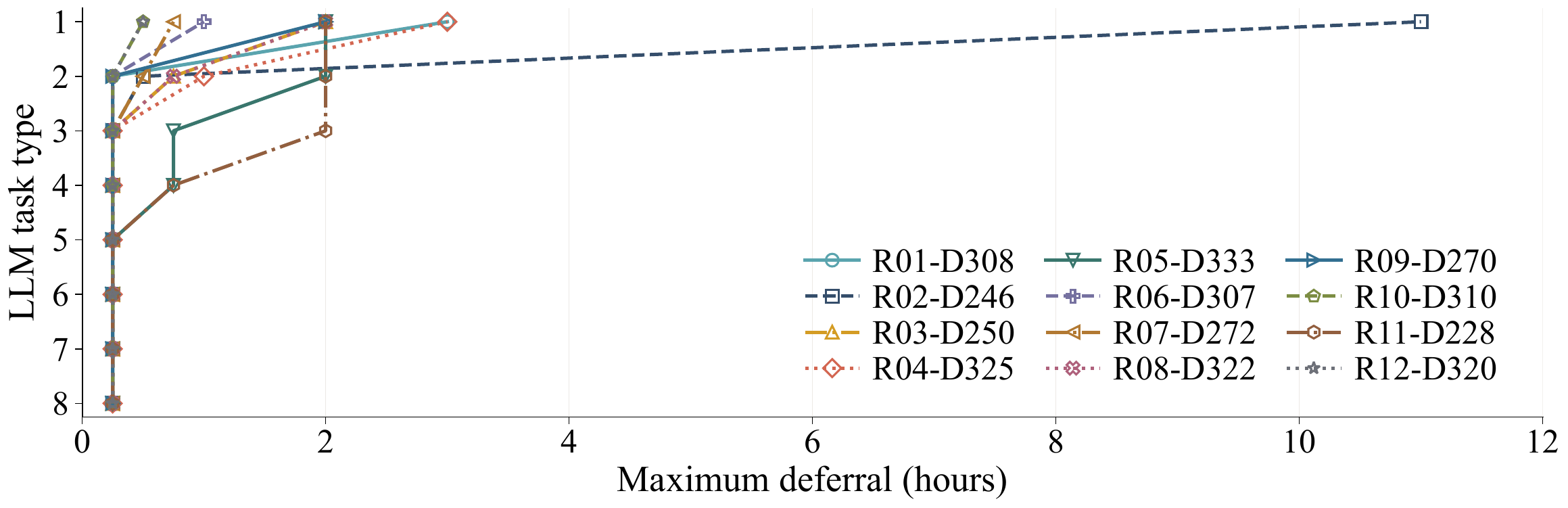}
    \includegraphics[width=1\linewidth]{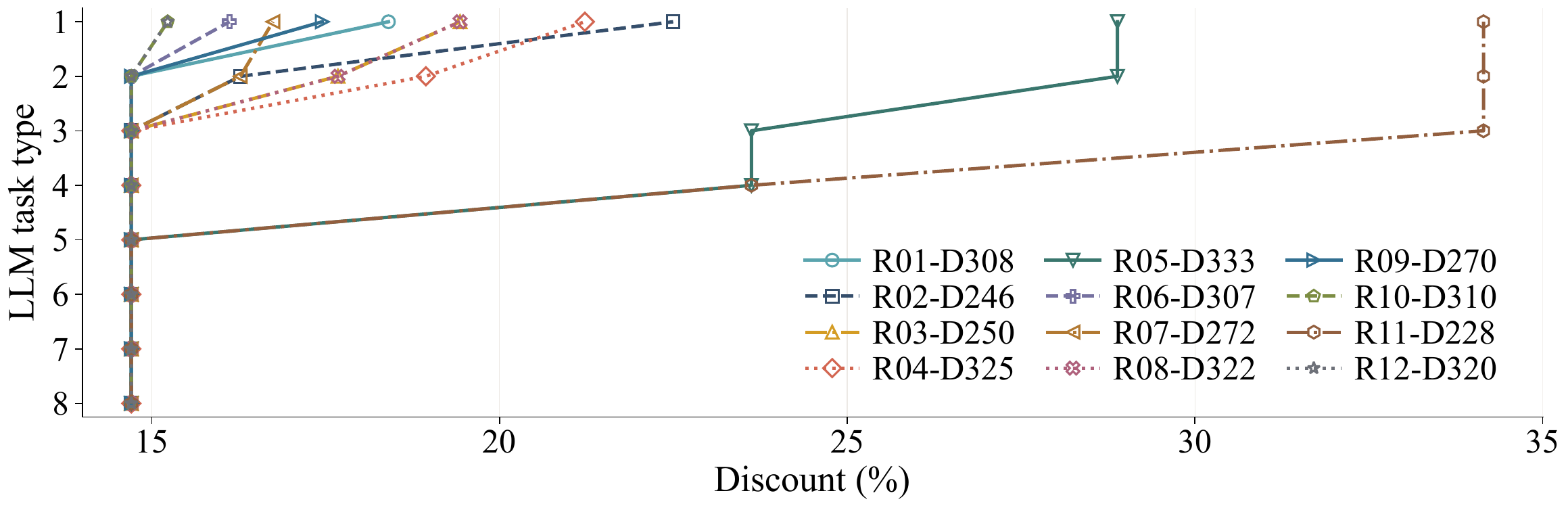}
    \caption{Contract menus under different LLM workload scenarios with a fixed power profile D02.}
    \label{fig:contract}
\end{figure}

We first analyze the contract menus under different LLM workload scenarios, fixing the power profile at D02. Notably, the contract menu does not depend on the power profile. As shown in Fig.~\ref{fig:contract}, the derived contract menus, \{maximum deferrals, discounts\}, are nonincreasing with the LLM task type. Concretely, the type-$1$ contract offers maximum deferrals of 3, 1, 2, and 2 hours under R04-D325, R06-D307, R09-D270, and R11-D228, respectively, with corresponding discounts of 21.23\%, 16.12\%, 17.45\%, and 34.15\%. Types $5$--$8$ receive the identical 0.25-hour maximum deferral and 14.71\% discount in all twelve scenarios. This result follows the ordering of effective delay sensitivities. Acquiring flexibility from a less delay-sensitive, i.e., lower value of $\lambda_i$, type requires less compensation for an enlargement in deferral. Therefore, our proposed method assigns longer scheduling windows to these types when the resulting capacity relief or grid import cost reduction justifies the additional discount expenditure. It is worth noting that the offered maximum deferral specifies a scheduling deadline, where the actual execution delay can be shorter.

The derived contract menus also show how IC constraints affect discount expenditure. Under R11-D228, types $2$ and $3$ both receive a 2-hour maximum deferral and a 34.15\% discount, whereas type-$4$ receives a 0.75-hour maximum deferral and a 23.62\% discount. As per \eqref{eq:16}, adjacent types with the same deferral receive the same discount, which explains the identical contract items in Fig.~\ref{fig:contract}. Moreover, the common 14.71\% discount for types $5$--$8$ follows from $\delta_I=\lambda_I f(1)=2.5/17$ and the equal one slot deferrals. The recursive discount formula also explains why a longer type-$1$ deferral does not necessarily imply a larger type-$1$ discount across scenarios. Although R04-D325 offers a 3-hour deferral, its type-$1$ discount is $12.92$ percentage points below that of R11-D228. The longer deferrals assigned to the intermediate types under R11-D228 increase the compensation passed to less delay-sensitive types through the IC constraints. Consequently, the contract design depends on both the scheduling value of flexibility and the compensation required across the entire menu.

Next, Table~\ref{tab:type_count_performance} presents the economic performance under varying numbers of participating types. In this experiment, the total workload and the immediate task share remain fixed, while the participating workload is regrouped into $I$ types with evenly spaced sensitivities in $[0.1,2.5]$. As $I$ increases from 2 to 10, the hourly profit decreases from $933.87$ to $856.09$ USD/h, i.e., an $8.33\%$ reduction, while the discount expenditure increases from $126.24$ to $203.63$ USD/h, i.e., a $61.31\%$ increase. In comparison, the day-ahead electricity cost remains within $118.68$--$119.06$ USD/h. Therefore, the observed profit variation mainly comes from the compensation expenditure. Referring to \eqref{eq:16}, changing the sensitivity levels and the workload assigned to each level affects both direct delay compensation and compensation induced by IC constraints. This experiment therefore measures the economic effect of different representation types and menu size. The variation becomes small at the upper end. Specifically, increasing $I$ from 8 to 10 raises profit by only $0.15\%$ and reduces discount expenditure by $0.64\%$, indicating that the economic results are not strictly monotone in the number of types.

\begin{table}[!t]
\centering
\caption{Hourly economic performance of the proposed method under varying participating type counts.}
\label{tab:type_count_performance}
\small
\setlength{\tabcolsep}{2pt}
\renewcommand{\arraystretch}{1.15}
    
    \begin{tabularx}{\columnwidth}{
        @{}
        >{\raggedright\arraybackslash}X
        *{5}{r}
        @{}
    }
    \toprule
    & \multicolumn{5}{c}{\textbf{Participating types}} \\
    \cmidrule(l){2-6}
    \textbf{Metric (USD/h)}
        & {2} & {4} & {6} & {8} & {10} \\
    \midrule
    Profit
        & 933.87 & 891.01 & 859.14 & 854.85 & 856.09 \\
    \addlinespace[2pt]
    Discount expenditure
        & 126.24 & 168.78 & 200.59 & 204.95 & 203.63 \\
    \addlinespace[2pt]
    Day-ahead electricity cost
        & 118.68 & 118.99 & 119.06 & 118.99 & 119.06 \\
    \bottomrule
    \end{tabularx}
\end{table}

\subsection{RQ1: Performance Evaluation} \label{sec:6.3}

\subsubsection{Varying LLM Workload Scenarios}
\begin{figure}
    \centering
    \includegraphics[width=1\linewidth]{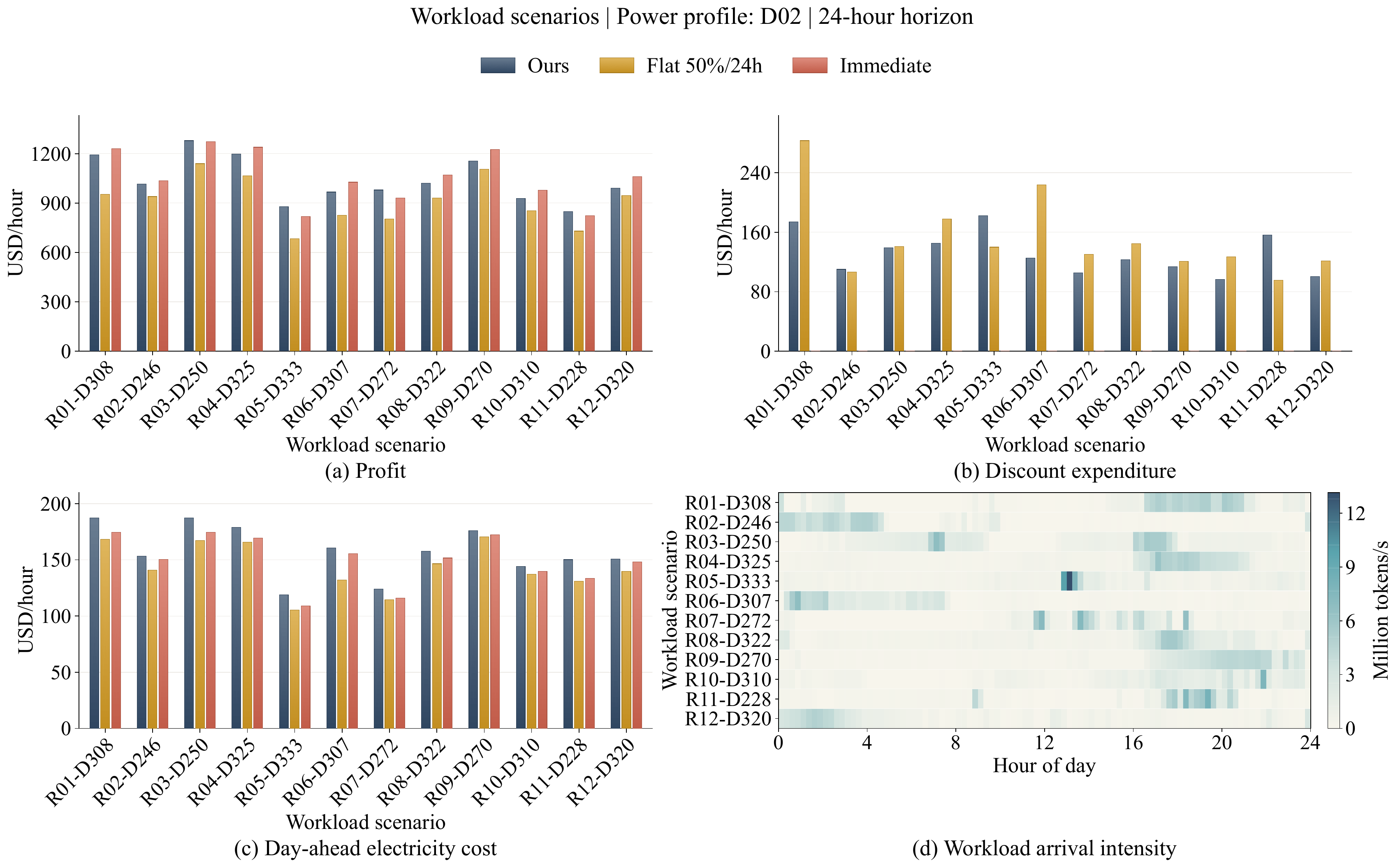}
    \caption{Comparison results under varying LLM workload scenarios and fixed power profile D02. Panels (a)--(c) report hourly financial metrics; panel (d) shows workload arrival intensity.}
    \label{fig:comparison_workload}
    \vspace{-2mm}
\end{figure}

Fig.~\ref{fig:comparison_workload} compares the three methods under 12 LLM workload scenarios while fixing the power profile as D02. Our proposed method schedules all arriving workloads subject to the contract deadlines.

Our proposed method achieves a higher profit than Flat 50\% $\backslash$ 24h in all 12 scenarios, with improvements ranging from $4.49\%$ under R09-D270 to $28.63\%$ under R05-D333. Averaged across the scenarios, our proposed method achieves an hourly profit of $1,037.71$ USD/h. Compared with $914.54$ USD/h for the flat contract, our proposed method increases the AI data center's average profit by $13.47\%$. Meanwhile, the average discount expenditure of our proposed method is $13.30\%$ lower than under the flat contract. These results demonstrate the performance of our proposed method. The rationale is that the flat contract applies a uniform $50\%$ discount to all LLM tasks willing to accept the 24-hour deferral. By contrast, our proposed method offers flexible shorter deferrals and smaller discounts as per the effective delay sensitivities of LLM tasks. For example, under R06-D307, the discount expenditure is $125.11$ USD/h for our proposed method, compared with $223.55$ USD/h for the flat contract.

The comparison with the benchmark Immediate depends on the LLM workload scenario, i.e., the arrival pattern of LLM tasks. Our proposed method achieves higher profits in R03-D250, R05-D333, R07-D272, and R11-D228. Under R05-D333, our proposed method achieves $877.58$ USD/h of AI data center profit, compared with $818.65$ USD/h for Immediate. Under the LLM workload scenario R05-D333, our proposed method improves AI data center profit by $7.20\%$ compared with Immediate. The reason is that the concentrated arrival burst in Fig.~\ref{fig:comparison_workload}(d) renders Immediate to discard $21.32\%$ of the arriving tokens due to the capacity constraint. In contrast, our proposed method leverages contract flexibility to process the excessive workload in later slots. Retaining this workload augments the AI data center's undiscounted service revenue by $251.13$ USD/h, which surpasses the $182.21$ USD/h discount expenditure plus the $9.99$ USD/h in additional grid import cost. By doing so, our proposed method raises the AI data center profit by $58.94$ USD/h. In comparison, under R12-D320, Immediate discards only $2.71$\% of the tokens and earns $1,059.52$ USD/h, which exceeds our proposed method by $69.02$ USD/h. In this case, the additional revenue from retaining the excessive workload does not surpass the discount expenditure and the grid import cost. Since the candidate deferral set starts at one slot, participating types also require positive discounts even when additional flexibility has limited economic value. In summary, these results show that our proposed method improves AI data center profit compared with the benchmark Immediate under certain LLM workload arrival patterns.

\subsubsection{Varying Power Profiles}
\begin{figure}[!t]
    \centering
    \includegraphics[width=1\linewidth]{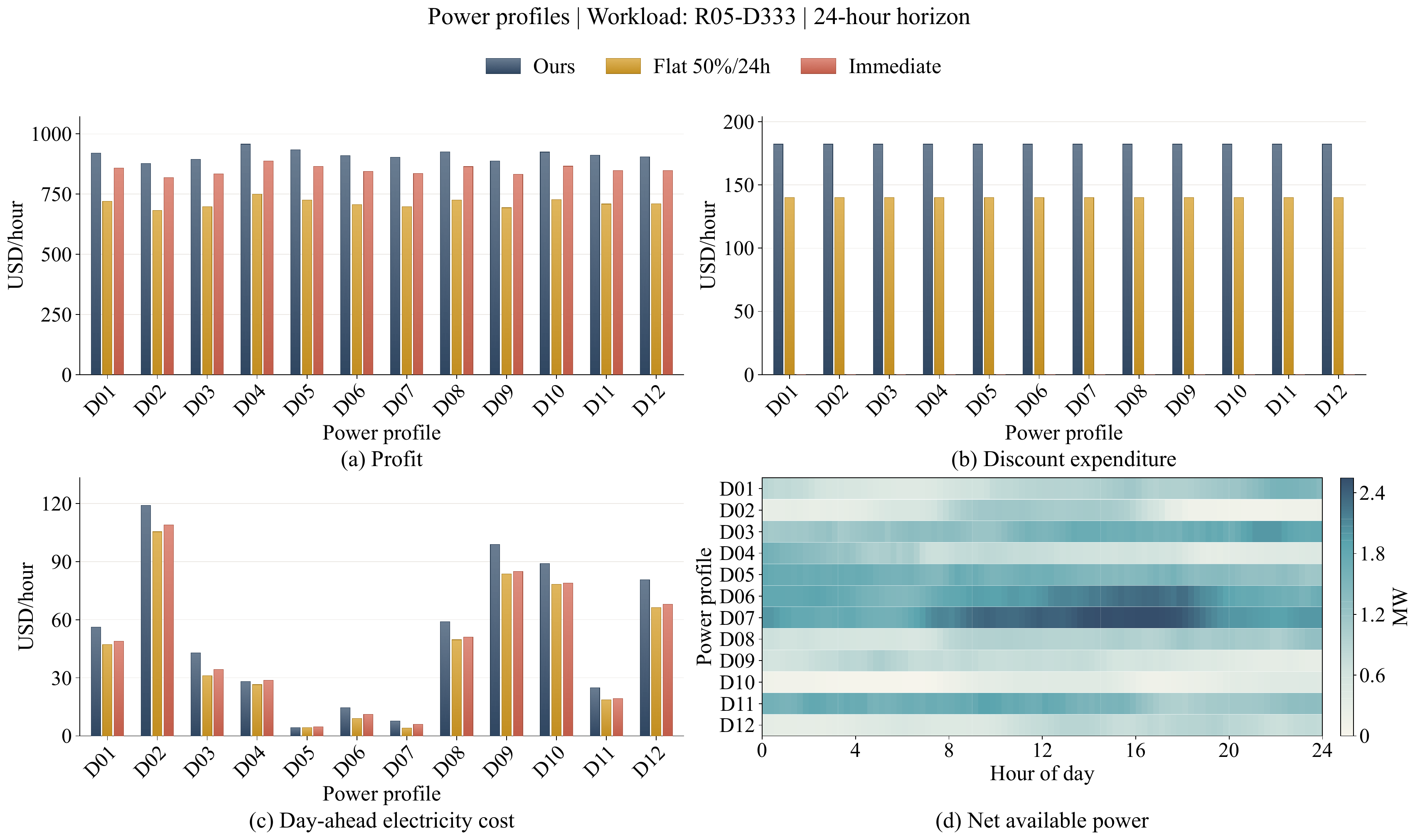}
    \caption{Comparison results under varying power profiles and fixed workload R05-D333. Panels (a)--(c) report hourly financial metrics; panel (d) shows the given PPA and PV power in MW.}
    \label{fig:comparison_power}
    \vspace{-5mm}
\end{figure}

Fig.~\ref{fig:comparison_power} compares results across varying power profiles while fixing the LLM workload scenario to R05-D333. Our proposed method achieves the highest profit in every profile, improving the AI data center profit by $27.29\%$--$29.46\%$ over Flat 50\% $\backslash$ 24h and by $6.60\%$--$8.06\%$ over Immediate. For instance, under D08, the profits of our proposed method, the flat contract, and Immediate are $925.06$, $725.48$, and $864.11$ USD/h, respectively. The profit advantage persists across these profiles because the same concentrated workload burst remains available for rescheduling.

\begin{figure}[!t]
    \centering
    \includegraphics[width=1\linewidth]{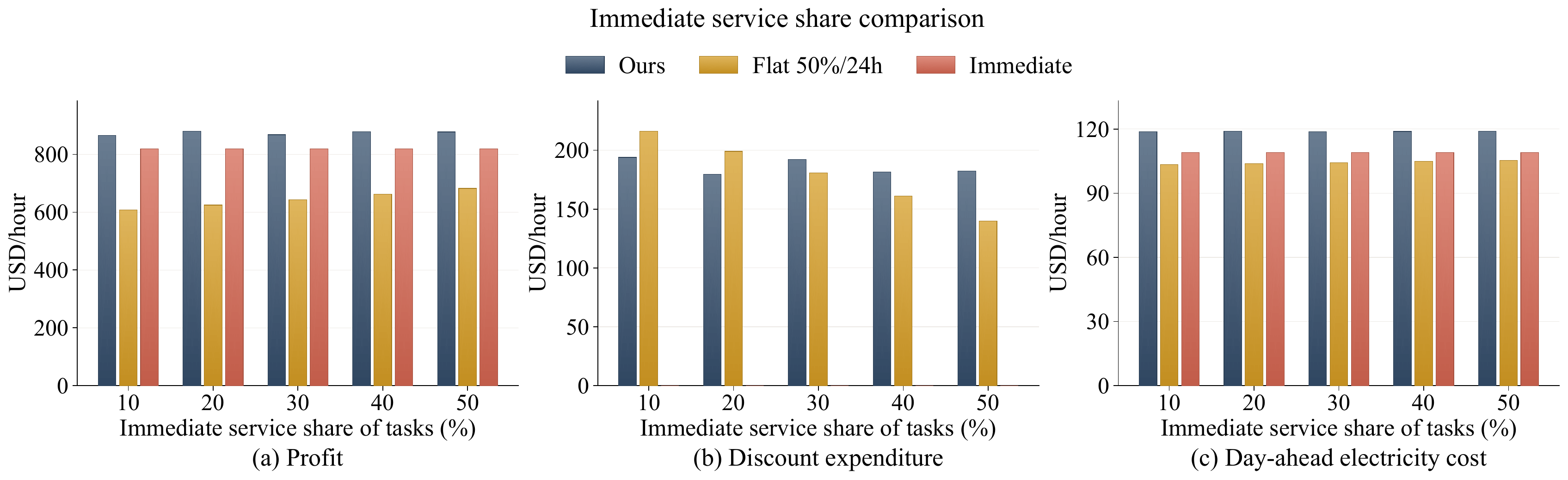}
    \caption{Comparison results as the immediate service share of task occurrences varies.}
    \label{fig:vary_immediate_share}
    \vspace{-2mm}
\end{figure}

The discount expenditure of our proposed method remains $182.21$ USD/h across all profiles, while its day-ahead grid import cost varies from $4.30$ USD/h under D05 to $118.99$ USD/h under D02. The unchanged compensation expenditure suggests that the contract menu is mainly driven by LLM workload and AI data center capacity in the tested profiles. Notably, our proposed method does not always yield the lowest grid import cost. Under D02, its day-ahead grid import cost is $118.99$ USD/h, higher than the $105.43$ and $109.01$ USD/h for the flat contract and Immediate, respectively. This is because our proposed method processes more LLM workload, increasing grid import costs. Therefore, the higher AI data center profit of our proposed method reflects the balance among retained service revenue, discount expenditure, and energy cost in \eqref{eq:14}.

\subsubsection{Varying Immediate Service Shares}
Fig.~\ref{fig:vary_immediate_share} presents the results as the immediate service share of LLM tasks varies from $10\%$ to $50\%$. The hourly profit of our proposed method remains between $866.00$ and $880.17$ USD/h, exceeding Immediate by $5.78\%$--$7.52\%$ and the flat contract by $28.63\%$--$42.41\%$. The day-ahead grid import cost of our proposed method also remains within a narrow range of $118.76$--$118.99$ USD/h. For the flat contract, increasing the immediate share reduces discount expenditure from $216.15$ to $139.97$ USD/h and increases profit from $608.09$ to $682.26$ USD/h. Immediate remains at $818.65$ USD/h because it applies zero discount to every LLM task. In comparison, our proposed method adjusts the contract menu as the type allocation changes, which balances the reduction in discounted workload against the loss of scheduling flexibility.

\subsection{RQ2: Scalability Evaluation} \label{sec:6.4}

\begin{figure}
    \centering
    \includegraphics[width=1\linewidth]{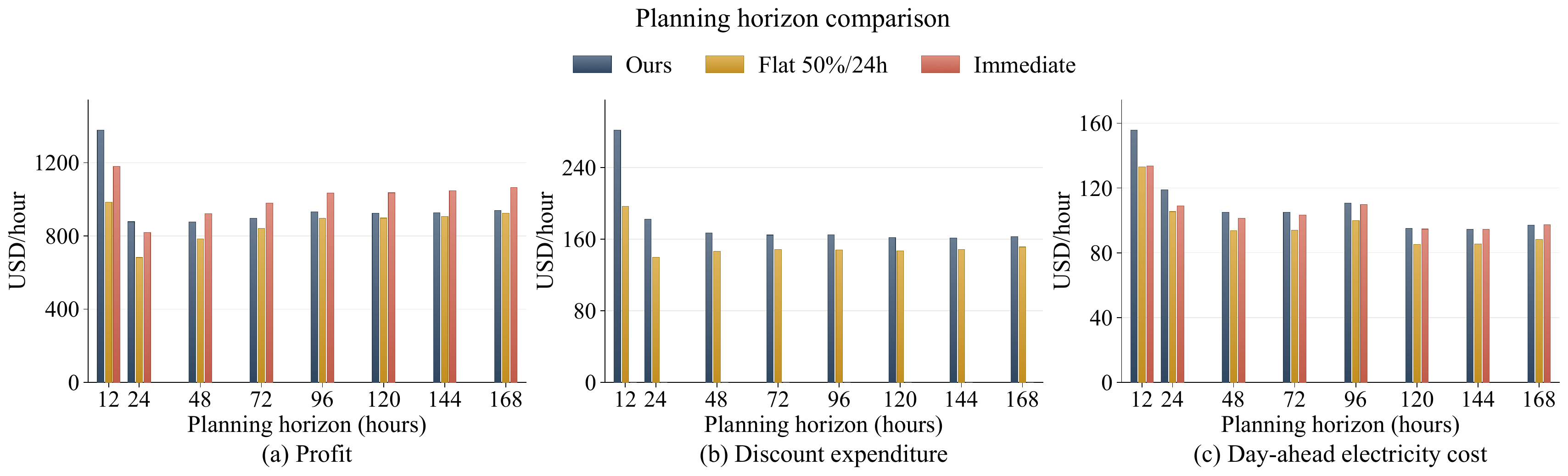}
    \caption{Comparison results as the planning horizon varies over contiguous observed workload and power windows ending at a common endpoint. Financial metrics are averaged over each horizon and reported in USD/h.}
    \label{fig:vary_horizon}
    \vspace{-2mm}
\end{figure}

\subsubsection{Economic Performance over Longer Horizons}
Fig.~\ref{fig:vary_horizon} presents the performance of our proposed method as the optimization horizon increases from $12$ to $168$ hours. The horizon comparison uses different contiguous workload and power windows that end at the same point. Our proposed method produces feasible contract menus and schedule plans for all tested horizons and achieves a higher profit than the Flat 50\% $\backslash$ 24h benchmark. When we set the optimization horizon to 12 hours, our proposed method achieves an AI data center profit of 1,378.04 USD/h, improving by 40.10\% and 16.81\% compared with Flat and Immediate. When we set the optimization horizon to 168 hours, our proposed method achieves an AI data center profit of 938.76 USD/h, an improvement of only 1.68\% over Flat. The rationale comes from two factors: 1) the long optimization horizon will spread short-term high profits, and 2) the benefits of our proposed method are limited without concentrated LLM task arrivals.

As we add more days, the benchmark token discard fraction decreases from 27.73\% at 12 hours to 2.97\% at 168 hours, reducing the relative revenue benefit of retaining the burst workload. Consequently, the Immediate benchmark surpasses our proposed method from 48 hours onward and achieves the AI data center profit of 1,065.57 USD/h at 168 hours, compared with 938.76 USD/h for our proposed method. These results show that the method remains feasible over longer horizons, while the profitability of purchasing flexibility depends on the frequency and severity of capacity shortages within the selected window.

\begin{table}[!t]
\centering
\caption{Algorithm runtime and speedup under different optimization horizons and numbers of participating types. For each horizon, the first row reports the cumulative scheduling runtime (s), and the parenthesized second row reports its speedup over group-level scheduling. Both runtimes are medians of three runs.}
\label{tab:horizon_user_types}
\small
\renewcommand{\arraystretch}{1.15}
\setlength{\tabcolsep}{2pt}

\begin{tabular*}{\columnwidth}{
    @{\extracolsep{\fill}}
    c
    *{5}{r}
    @{}
}
\toprule
& \multicolumn{5}{c}{\textbf{Participating types}} \\
\cmidrule(l){2-6}
\textbf{Horizon (h)}
    & {2} & {4} & {6} & {8} & {10} \\
\midrule
12  & 0.008 & 0.012 & 0.021 & 0.032 & 0.039 \\[-2pt]
    & (0.97$\times$) & (1.02$\times$) & (1.00$\times$) & (1.10$\times$) & (1.13$\times$) \\[2pt]
24  & 0.010 & 0.014 & 0.022 & 0.036 & 0.044 \\[-2pt]
    & (2.35$\times$) & (3.23$\times$) & (3.16$\times$) & (3.02$\times$) & (3.15$\times$) \\[2pt]
48  & 0.014 & 0.020 & 0.030 & 0.046 & 0.058 \\[-2pt]
    & (8.34$\times$) & (8.89$\times$) & (8.73$\times$) & (5.77$\times$) & (5.92$\times$) \\[2pt]
72  & 0.018 & 0.025 & 0.039 & 0.059 & 0.074 \\[-2pt]
    & (10.25$\times$) & (11.67$\times$) & (11.65$\times$) & (13.72$\times$) & (14.02$\times$) \\[2pt]
96  & 0.025 & 0.036 & 0.054 & 0.077 & 0.090 \\[-2pt]
    & (10.66$\times$) & (15.64$\times$) & (11.82$\times$) & (15.03$\times$) & (15.88$\times$) \\[2pt]
120 & 0.029 & 0.046 & 0.069 & 0.096 & 0.118 \\[-2pt]
    & (13.26$\times$) & (17.02$\times$) & (13.34$\times$) & (12.76$\times$) & (13.02$\times$) \\[2pt]
144 & 0.037 & 0.058 & 0.083 & 0.119 & 0.173 \\[-2pt]
    & (13.95$\times$) & (17.35$\times$) & (13.42$\times$) & (12.43$\times$) & (13.63$\times$) \\[2pt]
168 & 0.045 & 0.072 & 0.103 & 0.164 & 0.245 \\[-2pt]
    & (12.65$\times$) & (16.21$\times$) & (12.66$\times$) & (10.79$\times$) & (11.43$\times$) \\
\bottomrule
\end{tabular*}
\end{table}

\subsubsection{Computational Scalability}
Table~\ref{tab:horizon_user_types} reports the median algorithm runtime under different optimization horizons and participating type counts. For eight participating types, the runtime of our proposed method increases from 0.032 s at 12 hours to 0.036 s at 24 hours and 0.164 s at 168 hours. Even for the largest tested case, a 168-hour horizon with ten participating types, the algorithm finishes in 0.245 s, compared with 2.804 s for group-level scheduling, an 11.43-fold speedup. At a fixed 24-hour horizon, increasing the number of participating types from 2 to 10 increases runtime only from 0.010 to 0.044 s. Therefore, increasing either the temporal dimension or the number of types raises the computational burden. However, our proposed algorithm can still derive the contract menu and LLM task scheduling plan swiftly.

The parenthesized ratios in Table~\ref{tab:horizon_user_types} quantify the computational benefit of cumulative scheduling. For horizons of 48 hours or longer, the speedup ranges from 5.77 to 17.35, with the largest ratio observed at 144 hours and four participating types. Both formulations use the same Benders algorithm, input arrays, and solver settings. All three repetitions converge for every tested pair, and their certified objective intervals agree within the prescribed tolerances. Therefore, the observed runtime reduction demonstrates the effectiveness of the proposed cumulative scheduling method.

The computational performance of our proposed method follows the problem transformation and decomposition in Sections~\ref{sec:4.2} and \ref{sec:5}. Task aggregation removes the individual LLM tasks from the scheduling optimization, and the cumulative representation reduces the scheduling variables from $\mathcal O(IS^2)$ to $\mathcal O(IS)$. The algorithm further separates the discrete contract decisions from the continuous scheduling problem. These reductions keep the scheduling subproblem compact as the horizon grows. The algorithm runtime still depends on the master problem and its generated cuts, so the measurements do not imply a linear scaling law or strictly increasing runtime for every instance. However, Table~\ref{tab:horizon_user_types} demonstrates practical computational tractability over the tested horizons and type counts.

\subsection{Illustrative LLM Workload Scheduling} \label{sec:6.5}

\begin{figure}[!t]
    \centering
    \includegraphics[width=1\linewidth]{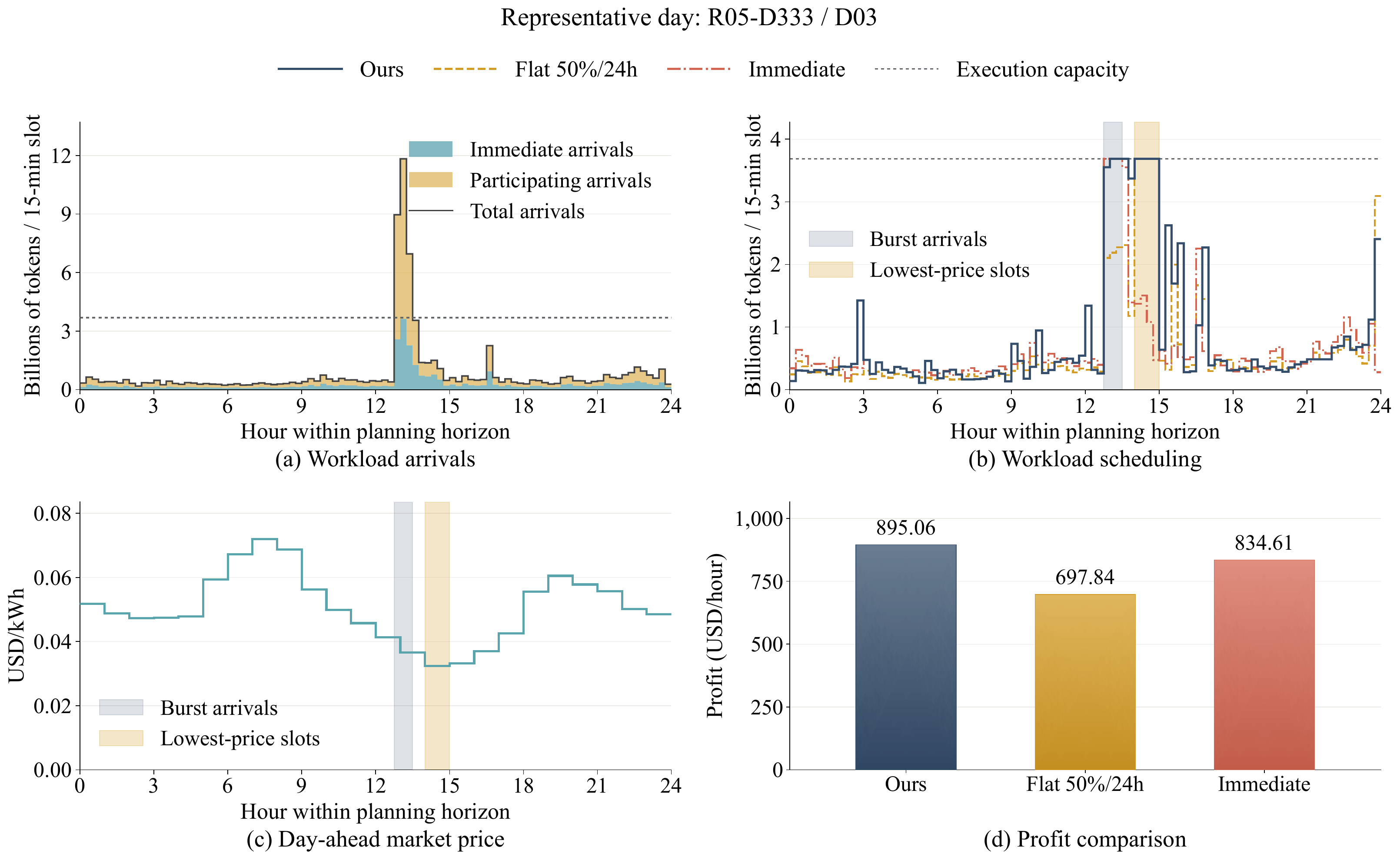}
    \caption{Representative-day workload arrivals, workload scheduling, day-ahead electricity price, and profit comparison under workload R05-D333 and power profile D03. The shaded intervals in panels (b) and (c) identify the burst arrivals and the lowest-price slots.}
    \label{fig:day}
    \vspace{-2mm}
\end{figure}

Lastly, we present the workload scheduling and profit comparison under workload R05-D333 and power profile D03 in Fig.~\ref{fig:day}. We select D03 because its lowest-price slots occur after the burst arrival slots and do not overlap with them. As shown in Fig.~\ref{fig:day}(a), the burst spans hours 12.75--13.50, and arrivals reach 11.83 billion tokens during hour 13.00--13.25, compared with the execution capacity of 3.69 billion tokens per slot. Our proposed method uses the participating workload's scheduling windows to distribute the burst across later slots. In Fig.~\ref{fig:day}(b), it processes all 78.28 billion arriving tokens over the day.

Fig.~\ref{fig:day}(c) illustrates the misalignment between workload arrivals and the grid import prices. The lowest grid import price is 0.03240 USD/kWh during hours 14.00--15.00, whereas the price at the peak arrival slot is 0.03664 USD/kWh. The identical shaded intervals in Figs.~\ref{fig:day}(b) and (c) distinguish the burst arrivals from the lowest-price slots, allowing a direct comparison with the execution schedules. Therefore, the scheduler must jointly account for the arrival slots, contract deadlines, processing capacity, electricity prices, and the given PPA and PV supply when determining execution slots.

Fig.~\ref{fig:day}(d) compares the profit of the AI data center under the three methods. Our proposed method achieves 895.06 USD/h, compared with 697.84 USD/h for Flat 50\%/24h and 834.61 USD/h for Immediate, corresponding to improvements of 28.26\% and 7.24\%, respectively. Both benchmarks discard 21.32\% of arriving tokens under their overflow admission rules, while our proposed method retains all arrivals. The additional service revenue exceeds the discount expenditure and additional energy cost, thereby increasing the AI data center's profit.

\section{Conclusion} \label{sec:7}
In this paper, we investigated joint contract menu design and energy-aware LLM workload scheduling for AI data centers, with the aim of maximizing the profit of AI data centers while satisfying users' private needs. We utilized contract theory to account for information asymmetry caused by the private effective delay sensitivities of LLM tasks between the AI data center and LLM users. We developed a Benders decomposition algorithm based on analytical discount elimination and cumulative scheduling. Simulation experiments showed that our proposed method increased the AI data center's average hourly profit by 13.47\% over Flat 50\%/24h across the 12 workload scenarios. Under the default workload, it achieved higher profits than both benchmarks across all 12 power profiles, improving by 27.29\%–29.46\% over the Flat contract and 6.60\%–8.06\% over Immediate. The contract menu analysis showed that less delay-sensitive types generally offered more scheduling flexibility, while IC constraints linked the discounts across types. Therefore, the compensation required for flexibility depended on the entire contract menu. In the representative day, our proposed method processed all 78.28 billion arriving tokens. The additional service revenue surpassed the discount expenditure and additional grid import cost, increasing the AI data center profit by 7.24\% over Immediate. Moreover, the proposed schedule achieved a 9.58\% lower import-weighted grid import price than Immediate. The economic benefit of the proposed method depended on the frequency and severity of workload bursts relative to the available capacity. For computational performance, the algorithm solved the largest tested instance, comprising a 168-hour horizon and ten participating types, in 0.245 s, demonstrating the practical tractability of our proposed method.
\ifCLASSOPTIONcaptionsoff
  \newpage
\fi

\bibliographystyle{IEEEtran}
\bibliography{zhan}

\vfill

\end{document}